\documentclass[10pt,journal,twocolumn]{IEEEtran}
\usepackage{amsthm}
\newtheorem{assumption}{Assumption}
\usepackage[dvips]{graphicx}
\usepackage{latexsym}
\usepackage{epsfig}
\usepackage{color}
\usepackage{amsmath}
\usepackage{amssymb}
\usepackage{upgreek}
\usepackage{amsxtra}
\usepackage{enumitem}
\usepackage{booktabs}
\usepackage{float}
\usepackage[T1]{fontenc}
\usepackage{setspace}
\usepackage{balance}
\usepackage{diagbox}
\usepackage{epstopdf}
\usepackage{amsthm}
\usepackage{dsfont} 
\usepackage{multirow}
\usepackage[hidelinks,colorlinks=true,allcolors=blue]{hyperref}
\usepackage{tabularx,colortbl}
\usepackage[table]{xcolor}
\usepackage{lscape}
\usepackage{url}
\usepackage{cite}
\usepackage{algorithm}
\usepackage{algpseudocode}
\usepackage[ subrefformat=parens,labelformat=parens, caption=false, font=footnotesize]{subfig}
\usepackage{mathtools}
\usepackage{units}
\usepackage{cases}
\usepackage{pifont}
\newcommand{\cmark}{\ding{51}}
\newcommand{\xmark}{\ding{55}}

\newcommand{\Tpow}{{\sf T}}
\newcommand{\Invpow}{{\sf -1}}
\newcommand{\Strpow}{{\sf *}}
\newcommand{\Hpow}{{\sf H}}

\newtheorem{lemma}{\textbf{Lemma}}

\newtheorem{remark}{\textbf{Remark}}

\newtheorem{theorem}{Theorem}

\usepackage[cmintegrals]{newtxmath}

\def\BibTeX{{\rm B\kern-.05em{\sc i\kern-.025em b}\kern-.08em
    T\kern-.1667em\lower.7ex\hbox{E}\kern-.125emX}}

\makeatother

\makeatletter
\def\ps@IEEEtitlepagestyle{%
  \def\@oddfoot{\mycopyrightnotice}%
  \def\@oddhead{\hbox{}\@IEEEheaderstyle\leftmark\hfil\thepage}\relax
  \def\@evenhead{\@IEEEheaderstyle\thepage\hfil\leftmark\hbox{}}\relax
  \def\@evenfoot{}%
}
\makeatother

\def\mycopyrightnotice{%
  \begin{minipage}{\textwidth}
  \centering \scriptsize
    This work has been accepted for publication in IEEE Transactions on Wireless Communications. \copyright~2026 IEEE. Personal use of this material is permitted. Permission from IEEE must be obtained for all other uses, in any current or future media, including reprinting/republishing this material for advertising or promotional purposes, creating new collective works, for resale or redistribution to servers or lists, or reuse of any copyrighted component of this work in other works. 
    \end{minipage}
    }

\begin{document}

\title{Unified Statistical Analysis of Outdoor THz Links Under Joint Path Loss, Fog, Misalignment, and Mixture-Gamma Fading}

\author{
        Almutasem Bellah Enad, \IEEEmembership{Graduate Student Member, IEEE,}
        Chintha Tellambura, \IEEEmembership{Fellow, IEEE}%
\thanks{ 
Almutasem Bellah Enad and Chintha Tellambura are with the Department of Electrical and Computer Engineering, University of Alberta, Edmonton, AB, T6G 1H9, Canada. (e-mail: almutasem.enad@ualberta.ca, ct4@ualberta.ca).}}

\maketitle
\begin{abstract}
Outdoor terahertz (THz) links are simultaneously impaired by free-space path loss, fog-induced molecular attenuation, beam misalignment, and mixture-Gamma (MG) small-scale fading. However, existing analytical frameworks typically treat these impairments separately, resulting in an incomplete characterization of performance. This paper develops the first unified statistical framework for composite outdoor THz channels that jointly captures all four impairments. Specifically, we derive closed-form expressions for both the probability density function (PDF) and the moment-generating function (MGF) of the instantaneous signal-to-noise ratio (SNR) in terms of the $I$-function, thereby providing a complete statistical characterization of the composite channel. Building on these results, we obtain exact closed-form expressions for the average bit error rate (BER), outage probability, and ergodic capacity. As the principal theoretical contribution, we derive a new asymptotic expansion of the $I$-function in the vicinity of the origin and apply it to obtain tractable high-SNR approximations for these performance metrics. The resulting asymptotic expressions reveal the dominant impairments and scaling behavior of outdoor THz channels, while the MGF formulation provides a computationally efficient and independently verifiable alternative to the PDF-based analysis. Extensive Monte Carlo simulations confirm the accuracy of the proposed analytical framework over a wide range of channel and system parameters.
\end{abstract}


\section{Introduction}
\IEEEPARstart{T}{erahertz} (THz) communications, operating from 100~GHz to 10~THz, are a key enabler for beyond-5G and 6G networks, offering abundant bandwidth to support terabit-per-second (Tbps) data rates, ultra-low latency, and high-resolution sensing~\cite{jornet2024evolution,Sarieddeen2021Overview}. These capabilities are expected to underpin emerging applications such as holographic telepresence, extended reality, and integrated sensing and communication (ISAC)~\cite{rajatheva2020white,Sarieddeen2021Overview}.

The impetus for this transition is both practical and fundamental. The sub-6\,GHz and mmWave bands are approaching spectral saturation and cannot supply the tens-of-GHz of contiguous bandwidth required to sustain the Tbps throughput and centimeter-level sensing resolution targeted by 6G~\cite{jornet2024evolution,rajatheva2020white}. The THz band, spanning roughly $0.1$--$10$\,THz, offers this largely untapped spectrum and is therefore widely regarded as a key physical-layer enabler for next-generation networks~\cite{Sarieddeen2021Overview,9766110}. However, moving to THz is not a mere frequency rescaling of established microwave or mmWave analyses: propagation mechanisms that are negligible or mild at lower frequencies become first-order impairments at THz and, critically, act simultaneously on the link~\cite{9591285,9766110}.

Realizing this potential requires overcoming propagation impairments that are substantially more severe than at microwave and mmWave frequencies, making accurate, analytically tractable channel models indispensable for system design and performance evaluation~\cite{Sarieddeen2021Overview,9591285}. The dominant impairment is large free-space path loss, further aggravated by frequency-selective molecular absorption, primarily from water vapor and oxygen, which limits both transmission distance and usable bandwidth~\cite{9591285,Sarieddeen2021Overview}. Atmospheric fog introduces additional stochastic attenuation through Mie scattering because the THz wavelength is comparable to fog droplet size; this effect is commonly modeled as Gamma-distributed random attenuation~\cite{7500472}. To compensate for these severe losses, THz systems use highly directive, high-gain antennas, which makes them particularly susceptible to beam misalignment due to wind sway, mechanical vibration, or user mobility~\cite{Sarieddeen2021Overview}. Even small pointing errors can substantially reduce effective antenna gain, further degrading link reliability under fog attenuation and small-scale fading~\cite{Sarieddeen2021Overview}. Although outdoor THz propagation is predominantly line-of-sight (LOS), residual multipath remains significant. Recent measurement campaigns show that the mixture-Gamma (MG) distribution accurately characterizes the resulting fading, outperforming conventional Nakagami-$m$ and Rician models by capturing the multimodal, heavy-tailed behavior observed in practical outdoor THz channels~\cite{papasotiriou2023outdoor,10663782,9368251,11362947,enad2025theoretical}.

\begin{table*}[t]
\centering
\caption{Comparison With Existing Performance-Analysis Frameworks}
\label{tab:gap_table}
\begin{tabular}{|l|c|c|c|c|c|c|c|c|c|}
\hline
\multirow{2}{*}{\textbf{Reference}} & \multicolumn{4}{c|}{\textbf{Channel Effects}} & \multicolumn{5}{c|}{\textbf{Analysis}} \\
\cline{2-10}
 & FSPL & Fog & Misalignment & MG & PDF & MGF & BER & Outage & Capacity \\
\hline
\cite{papasotiriou2023outdoor}           & \xmark        &\xmark        &\xmark        & \cmark & \cmark &\xmark        &\xmark       &\xmark        &\xmark        \\
\hline
\cite{10663782}                          & \cmark &    \xmark    & \cmark & \cmark & \cmark &     \xmark   & \cmark & \cmark & \cmark \\
\hline
\cite{9368251}                           &   \xmark     &   \xmark     &  \xmark      & \cmark & \cmark &      \xmark  &  \xmark      &  \xmark      &     \xmark   \\
\hline
\cite{11362947}                          & \cmark &     \xmark   &     \xmark   & \cmark &    \xmark    & \cmark & \cmark &    \xmark    &    \xmark    \\
\hline
\cite{electronics12061336}               & \cmark & \cmark & \cmark &\xmark        & \cmark &      \xmark  &  \xmark      &   \xmark     & \cmark \\
\hline
\cite{enad2026symbolerroranalysislinear} & \cmark &    \xmark    &      \xmark  & \cmark & \cmark &     \xmark   & \cmark &    \xmark    &   \xmark     \\
\hline
\cite{7858665}                           &    \xmark    & \cmark &    \xmark    &     \xmark   & \cmark &    \xmark    & \cmark & \cmark & \cmark \\
\hline
\cite{8994174}                           &    \xmark    & \cmark &  \xmark      &   \xmark     & \cmark &   \xmark     &   \xmark     &      \xmark  & \cmark \\
\hline
\textbf{Proposed work} & \cmark & \cmark & \cmark & \cmark & \cmark & \cmark & \cmark & \cmark & \cmark \\
\hline
\end{tabular}
\end{table*}

\subsection{Related Work and Motivation}
Existing analytical studies have examined these impairments largely in isolation. For THz channel characterization, researchers have developed measurement- and ray-tracing-based models to capture the combined effects of spreading loss and frequency-selective molecular absorption~\cite{nie,suen,9591285}, while recent measurement campaigns have established the MG distribution as an accurate small-scale fading model for outdoor THz links~\cite{papasotiriou2023outdoor,9368251,11362947,enad2025theoretical}. In the free-space optical (FSO) literature, from which many THz analyses borrow their methodologies, researchers have extensively studied composite models that jointly account for atmospheric attenuation, turbulence, and pointing errors~\cite{elsayed,farid2007outage}. Pointing-error statistics in particular have received considerable attention: the zero-boresight model of~\cite{farid2007outage}, together with more recent treatments that account for high antenna directivity and platform jitter in mmWave/THz links~\cite{dabiri}, are now standard. Atmospheric and fog-induced attenuation has likewise been modeled through Gamma-type random-attenuation distributions~\cite{singh,7858665,8994174}.

A rich family of generalized composite fading models has also been proposed, including the $\alpha$-$\mu$, $\kappa$-$\mu$, and $\alpha$-$\kappa$-$\mu$ shadowed distributions~\cite{yacoub2007kappamu,alkmshadowed}, the double shadowed $\kappa$-$\mu$ model~\cite{simmons2019doubleshadowed}, $\alpha$-$\eta$-$\mu$/inverse-Gamma composites~\cite{aemu_iga}, and the fluctuating two-ray (FTR) model~\cite{yadav2023ftr}, which flexibly capture diverse LoS, NLoS, and shadowed conditions. More closely related THz performance analyses have considered individual or partial combinations of the impairments of interest: $\alpha$-$\mu$ fading with pointing errors and random fog~\cite{badarneh2022thzfog}, pointing errors over FTR fading~\cite{yadav2023ftr}, transceiver hardware impairments~\cite{bhardwaj2023hwi}, random atmospheric absorption~\cite{bhardwaj2024generalized}, and the joint effect of rain and misalignment~\cite{boulogeorgos2022rain}. Although several of these models are mathematically more general than the MG distribution, the envelope family's generality alone is not the decisive criterion for an outdoor THz link; fidelity to measured outdoor THz fading is. We adopt the MG model because it is the distribution experimentally fitted to outdoor THz measurements~\cite{papasotiriou2023outdoor}, whereas more general models are typically assumed rather than calibrated to outdoor THz data, and it can approximate a wide range of fading conditions to any desired accuracy by increasing the number of components.

Table~\ref{tab:gap_table} summarizes the channel effects and analytical metrics treated by the most closely related works. As the table shows, each prior study addresses only a subset of the impairments present in a realistic outdoor THz link, and no existing framework jointly characterizes free-space path loss, fog-induced attenuation, beam misalignment, and MG small-scale fading. This gap is more than bookkeeping. Although the four impairments combine multiplicatively, they follow fundamentally different statistics: deterministic path loss, Gamma-type fog attenuation with a non-integer severity exponent, a power-law pointing-error distribution, and multi-component MG fading. Their product therefore does not reduce to any previously tabulated composite distribution, and independently combining per-impairment results is not possible here, because the non-integer fog exponent $q$ gives rise to fractional powers of Gamma functions, $\Gamma^{q}(\cdot)$, that lie outside the Meijer-$G$ and Fox-$H$ function classes and necessitate the more general $I$-function~\cite{rathie2012newgeneralizationgeneralizedhypergeometric}. Consequently, the joint statistical characterization pursued here is considerably more involved than analyzing, or naively combining, the individual impairments; moreover, independently combining existing results may yield overly optimistic performance predictions. These observations, together with the new near-origin $I$-function asymptotics developed in Appendix~\ref{app:asymptotic-proof}, constitute the core novelty of this work.

The THz channel considered here further differs from the optical links that inspired much of this methodology in several respects. First, THz path loss is dominated by strong, highly frequency-selective molecular absorption with no counterpart of comparable severity in the optical band. Second, whereas FSO links are limited by atmospheric turbulence (modeled by log-normal, Gamma--Gamma, or $\mathcal{M}$-distributions), outdoor THz links are predominantly LOS with residual multipath accurately described by the measurement-based MG distribution~\cite{papasotiriou2023outdoor}. Third, fog extinction, though modeled by a Gamma-type law in both bands, is comparatively milder at THz owing to the different operative scattering regime. These distinctions reinforce the need for a dedicated unified framework for accurately evaluating the outage probability, BER, and ergodic capacity of realistic outdoor THz links.

\subsection{Contributions}
Motivated by this gap, this paper develops a tractable analytical framework to characterize and evaluate composite outdoor THz channels subject to multiple simultaneous propagation impairments. The main contributions are summarized as follows. 
\begin{itemize}

    \item We develop a unified statistical model for outdoor THz links that jointly captures deterministic path loss, random fog attenuation, pointing errors, and MG small-scale fading, thereby characterizing their multiplicative interaction within a single analytical framework.

    \item We derive a new closed-form probability density function (PDF) of the instantaneous SNR, providing a tractable statistical characterization of the resulting composite THz channel.

    \item Based on the derived PDF, we obtain exact closed-form expressions for the outage probability, average BER, and ergodic capacity, enabling efficient performance evaluation under the combined channel impairments.

    \item We derive a new asymptotic expansion of the $I$-function near the origin and use it to obtain tractable high-SNR expressions for the outage probability, average BER, and ergodic capacity. These results characterize the limiting performance and reveal the dominant high-SNR scaling behavior of the composite channel.

    \item We derive closed-form expressions for the moment-generating functions (MGFs) of both the composite channel gain and the instantaneous SNR. Using the SNR MGF, we further obtain alternative expressions for the average BER and ergodic capacity. The BER framework covers both binary modulation and square $M$-QAM, with the latter expressed through a finite sum of MGF evaluations. The MGF-based results also provide an independent validation of the PDF-based analysis.

    \item We establish that the proposed framework generalizes the closest prior model in~\cite{10663782}: in the clear-air limit, the derived expressions reduce to the corresponding BER, outage, and capacity results therein, and it additionally accounts for random fog attenuation.

    \item Extensive Monte Carlo simulations validate the analytical results and demonstrate excellent agreement with the derived expressions over a wide range of channel and system parameters.

\end{itemize}

\subsection{Organization and Notation}

\subsubsection{Organization}
The remainder of this paper is organized as follows. Section~\ref{sec:system_model} presents the system and channel models and formulates the problem. Section~\ref{sec:perf_derivation} derives the PDF of the instantaneous SNR and presents exact and asymptotic performance analyses for the average BER, outage probability, and ergodic capacity. Section~\ref{sec:MGF-perf_derivation} develops the MGF of the instantaneous SNR and derives corresponding exact and asymptotic expressions for the average BER, outage probability, and ergodic capacity. Section~\ref{sec:simulation_results} presents numerical results and discussions. Section~\ref{sec:conclusion} concludes the paper and outlines the future research directions. The appendices provide proofs of the main theorems and lemmas, along with detailed derivations.

\subsubsection{Notation}
The operators $(\cdot)^{\Tpow}$, $(\cdot)^{\Strpow}$, $(\cdot)^{\Hpow}$, and $(\cdot)^{\Invpow}$ denote transpose, complex conjugation, Hermitian transpose, and inverse, respectively. Moreover, $|\cdot|$, $\|\cdot\|$, and $\mathrm{Tr}(\cdot)$ denote absolute value, Euclidean norm, and trace; $\mathbb{E}[\cdot]$ and $\Pr(\cdot)$ denote expectation and probability; and $\Re\{\cdot\}$ and $\Im\{\cdot\}$ denote real and imaginary parts. The notation $\mathcal{CN}(a,\sigma^2)$ represents a circularly symmetric complex Gaussian random variable with mean $a$ and variance $\sigma^2$, while $f(x)$ and $F(x)$ denote the PDF and CDF of a generic random variable. The Gaussian $Q$-function is $Q(x)=\frac{1}{\sqrt{2\pi}}\int_x^\infty e^{-u^2/2}\,du =\frac{1}{2}\operatorname{erfc}\!\left(\frac{x}{\sqrt{2}}\right)$, where $\operatorname{erfc}(\cdot)$ is the complementary error function. Furthermore, $\ln(\cdot)$ and $\Gamma(\cdot)$ denote the natural logarithm and gamma function, respectively. The notation $G_{p,q}^{m,n}\!\left[z\left\lvert \begin{smallmatrix} a_1,\ldots,a_p\\ b_1,\ldots,b_q\end{smallmatrix}\right.\right]$ denotes the Meijer $G$-function~\cite{prudnikov1986integrals}, whereas $ I_{p,q}^{m,n}\!\left[z\left\lvert \begin{smallmatrix} (a_1,b_1,e_1),\ldots,(a_p,b_p,e_p)\\ (c_1,d_1,f_1),\ldots,(c_q,d_q,f_q) \end{smallmatrix}\right.\right]$ denotes Rathie's $I$-function~\cite{rathie2012newgeneralizationgeneralizedhypergeometric}, defined by the Mellin--Barnes contour integral in~\eqref{eq:def}. For asymptotically positive functions $f$ and $g$, $f(x)=o(g(x))$ means that, for every $c>0$, $f(x)\leq c\,g(x)$ for all sufficiently large $x$, whereas $f(x)=O(g(x))$ means that this inequality holds for some $c>0$. Table~\ref{tab:notation} summarizes the principal notation; all remaining symbols are defined upon first use.

\begin{table}[!t]
\centering
\caption{Summary of Notation.}
\label{tab:notation}
\resizebox{\columnwidth}{!}{%
\begin{tabular}{c l}
\hline
\textbf{Symbol} & \textbf{Description} \\
\hline
\multicolumn{2}{l}{\textit{Signal and system}}\\
$x,\,y,\,n$                 & Transmitted symbol, received symbol, noise \\
$P_t,\,G_t,\,G_r$           & Transmit power; Tx/Rx antenna gains \\
$f,\,d,\,\bar{c}$           & Carrier frequency; link distance; speed of light \\
$B,\,N_0,\,E_{\mathrm{s}}$  & Bandwidth; noise PSD; symbol energy \\
$k_B,\,T$                   & Boltzmann constant; system temperature \\
$a$                         & Modulation-dependent constant \\
\hline
\multicolumn{2}{l}{\textit{Channel gains and SNR}}\\
$h_p,\,h_g,\,h_m,\,h_f$     & Path loss, fog, misalignment, MG fading gains \\
$h,\,\nu$                   & Overall channel gain; $\nu=\sqrt{P_tG_tG_r}\,h_p$ \\
$\gamma,\,\Upsilon$         & Instantaneous SNR; average SNR $E_{\mathrm{s}}/N_0$ \\
$\gamma_{\mathrm{thr}}$     & Outage SNR threshold \\
\hline
\multicolumn{2}{l}{\textit{Path loss and fog}}\\
$\varrho,\,K_{\text{abs}}$  & Path loss (spreading) exponent; absorption coeff. \\
$q,\,\varphi,\,z$           & Fog severity parameters; $z=4.343/(\varphi d)$ \\
\hline
\multicolumn{2}{l}{\textit{Beam misalignment}}\\
$\rho,\,S_0$                & Pointing coefficient; fraction of collected power \\
$\omega_z,\,r_1,\,\sigma_s$ & Beam width; aperture radius; pointing jitter \\
$\bar{v},\,\omega_{zeq}$    & Normalized beamwidth; equivalent beamwidth \\
\hline
\multicolumn{2}{l}{\textit{Mixture-Gamma fading}}\\
$K,\,\beta_i,\,\zeta_i,\,w_i$ & No.\ of components; shape, scale, weight \\
$\alpha_i$                  & $w_i\zeta_i^{\beta_i}/\Gamma(\beta_i)$ \\
\hline
\multicolumn{2}{l}{\textit{Performance metrics}}\\
$\mathrm{Pr}_{\mathrm{e}}$  & Average bit error rate \\
$\mathrm{Pr}_{\mathrm{out}},\,F_\gamma(\cdot)$ & Outage probability; CDF of $\gamma$ \\
$C_{\mathrm{erg}}$          & Ergodic capacity \\
$f_\gamma(\cdot),\,M_\gamma(s)$ & PDF and MGF of $\gamma$ \\
$M_h(s)$                    & MGF of channel gain $h$ \\
\hline
\multicolumn{2}{l}{\textit{Numerical evaluation}}\\
$\lambda,\,E$               & Gauss--Chebyshev, Gauss--Laguerre orders \\
$N$                         & Inner-series truncation order \\
$\tau_k,\,c$                & GCQ node; contour abscissa \\
$\xi_e,\,w_e,\,R_E$         & Laguerre abscissas, weights, remainder \\
\hline
\multicolumn{2}{l}{\textit{Special functions and operators}}\\
$\Gamma(\cdot),\,Q(\cdot)$  & Gamma function; Gaussian $Q$-function \\
$(a)_n$                     & Pochhammer symbol \\
${}_2F_1(\cdot)$            & Gauss hypergeometric function \\
$G_{p,q}^{m,n}[\cdot]$      & Meijer $G$-function \\
$H_{p,q}^{m,n}[\cdot]$      & Fox $H$-function \\
$I_{p,q}^{m,n}[\cdot]$      & $I$-function \\
$\mathbb{E}[\cdot],\,\mathrm{Pr}(\cdot)$ & Expectation; probability \\
$\Re\{\cdot\},\,\Im\{\cdot\}$ & Real and imaginary parts \\
\hline
\end{tabular}%
}%
\end{table}

\section{System Model and Problem Formulation}
\label{sec:system_model}
We consider a point-to-point, single-carrier outdoor THz communication link~\cite{11362947,11072420,10663782,8610080}, whose complex baseband received signal is given by
\begin{equation}
\label{eq:sys_model}
    y = \sqrt{P_t G_t G_r}\,h_p h_g h_m h_f\, x + n = h x + n,
\end{equation}
where $x$ is the transmitted symbol, $y$ the received symbol, and $n \sim \mathcal{CN}(0,N_0)$ is additive white Gaussian noise~\cite{11078009}. $P_t$ is the transmit power, and $G_t$, $G_r$ are the transmit and receive antenna gains. Defining $\nu \triangleq \sqrt{P_t G_t G_r}\,h_p$, the overall channel gain is $h = \nu h_g h_m h_f$, where $h_p$, $h_g$, $h_m$, and $h_f$ denote, respectively, the free-space path loss, the fog attenuation, the beam-misalignment (pointing-error) fading, and the small-scale fading. The instantaneous SNR is
\begin{equation}
\label{eq:snr}
    \gamma = \frac{E_{\mathrm{s}} |h|^2}{N_0} = \Upsilon |h|^2, \qquad \Upsilon \triangleq \frac{E_{\mathrm{s}}}{N_0}.
\end{equation}
The deterministic path loss $h_p$ combines spreading loss with molecular absorption and is modeled as~\cite{9591285}
\begin{equation}
\label{eq:path_loss}
    h_p = \left(\frac{\bar{c}}{4 \pi f d}\right)^{\frac{\varrho}{2}} e^{-\frac{1}{2} K_{\text{abs}} d},
\end{equation}
where $\bar{c}$ is the speed of light, $f$ the operating frequency, $d$ the link distance, $K_{\text{abs}}$ the molecular absorption coefficient~\cite{9591285}, and $\varrho$ denotes the path loss (spreading) exponent, with $\varrho=2$ for free-space LOS propagation; note that $\varrho$ is distinct from the pointing-error coefficient $\rho$ used in~\eqref{eq:misalignment_pdf}; consistent with measurement-based studies~\cite{9591285,10663782}. The fog attenuation $h_g$ is random with a Gamma-type distribution~\cite{7858665,8994174}, with PDF
\begin{equation}
\label{eq:fog_pdf}
    f_{h_g}(x) = \frac{z^{q}}{\Gamma(q)}\left[\ln\!\left(\frac{1}{x}\right)\right]^{q-1} x^{z-1}, \qquad 0 < x \leq 1,
\end{equation}
where $z = 4.343/(\varphi d)$ ($d$ in km), and $q$, $\varphi$ specify the fog severity. This Gamma-type fog-attenuation model has been adopted in several recent THz channel and performance studies~\cite{saeed2024thzdrone,bhardwaj2024generalized,bilgic2023dualhop} and is used here in consistency with that body of work. Beam misalignment $h_m$ is modeled via the zero-boresight model as~\cite{8610080}:
\begin{equation}
\label{eq:misalignment_pdf}
    f_{h_m}(x) = \frac{\rho^2}{S_0^{\rho^2}}\, x^{\rho^2-1}, \qquad 0 \leq x \leq S_0,
\end{equation}
where $S_0 = \mathrm{erf}(\bar{v})^2$, $\bar{v} = \sqrt{\pi/2}\,(r_1/\omega_z)$, $\omega_z$ is the beam width, $r_1$ the effective receiver-aperture radius, $\rho = \omega_{zeq}/(2\sigma_s)$, $\omega_{zeq}^2 = \omega_z^2\sqrt{\pi}\,\mathrm{erf}(\bar{v})/(2\bar{v}\,e^{-\bar{v}^2})$, and $\sigma_s^2$ is the pointing-error displacement variance.
The zero-boresight model in~\eqref{eq:misalignment_pdf}, originally proposed in~\cite{farid2007outage} for links with a circular receiver aperture, applies to a point-to-point THz link with a high-gain directional transmitter and a receiver of circular effective aperture radius $r_1$. It assumes a Gaussian beam profile with Rayleigh-distributed radial displacement, which suits high-gain aperture-type THz front-ends (horn, dielectric-lens, and reflector antennas) and is standard in the THz/FSO literature~\cite{8610080,10663782,farid2007outage}.
Electronically steered phased arrays, by contrast, exhibit pointing-error statistics governed by the array factor, per-element phase errors, and steering quantization~\cite{dabiri}. Our analysis, however, depends on~\eqref{eq:misalignment_pdf} only through its power-law form $f_{h_m}(x)\propto x^{\rho^2-1}$ on $[0,S_0]$, so any front-end whose misalignment statistics admit (or approximate) this form is covered directly, with $\rho$ and $S_0$ recalibrated accordingly. Small-scale fading $h_f$ is modeled by the MG distribution~\cite{papasotiriou2023outdoor},
\begin{equation}
\label{MGdist}
\resizebox{\columnwidth}{!}{$\displaystyle
    f_{h_f}(x) = \sum_{i=1}^K w_i\,\frac{\zeta_i^{\beta_i} x^{\beta_i-1} e^{-\zeta_i x}}{\Gamma(\beta_i)} = \sum_{i=1}^K \alpha_i\, x^{\beta_i-1} e^{-\zeta_i x}, \quad x \geq 0,$}
\end{equation}
where $K$ is the number of gamma components, $\zeta_i$, $\beta_i$, $w_i$ are the scale, shape, and weight of the $i$th component with $\sum_{i=1}^{K} w_i = 1$, and $\alpha_i \triangleq w_i \zeta_i^{\beta_i}/\Gamma(\beta_i)$.
The MG model is adopted because it best fits measured outdoor THz fading, outperforming the single-component Nakagami-$m$ and Rician models~\cite{papasotiriou2023outdoor}, and has since been used in subsequent outdoor THz studies~\cite{11362947,10663782,9368251,enad2026symbolerroranalysislinear,enad2025theoretical}.

\begin{lemma}\label{lem:pdf}
The PDF of the instantaneous SNR $\gamma$ in~\eqref{eq:snr} is
\begin{align}
\label{eq:pdf_gamma}
    f_{\gamma}(y) &= \sum_{i=1}^{K} \frac{\rho^2 z^{q} \alpha_i}{2\,\Upsilon^{\frac{\beta_i}{2}}\,\nu^{\beta_i}\,S_0^{\beta_i}}\, y^{\frac{\beta_i}{2}-1}\,
    I_{2,3}^{3,0}\!\left[ \left. \frac{\sqrt{y}\,\zeta_i}{\sqrt{\Upsilon}\,\nu\,S_0} \right| \right.\notag\\  &\hspace{-16mm}\left.
    \hspace{20mm}\begin{array}{c}
        (1+\rho^2-\beta_i,\,1,\,1),\ (1+z-\beta_i,\,1,\,q) \\
        (0,\,1,\,1),\ (\rho^2-\beta_i,\,1,\,1),\ (z-\beta_i,\,1,\,q)
    \end{array}
    \right],
\end{align}
\end{lemma}
\begin{IEEEproof}
See Appendix~\ref{app:proof_lemma1}.
\end{IEEEproof}
\noindent 
Where $I_{p,q}^{m,n}[\cdot]$ is the I-function defined in~\eqref{eq:def}-Appendix~\ref{app:proof_lemma1}.

\subsection{Performance Metrics}
\label{sec:perf_ana}Building on the closed-form PDF derived in~\eqref{eq:pdf_gamma}, this section characterizes the performance of the composite outdoor THz link through three standard metrics: the average BER, the outage probability, and the ergodic capacity. Each metric is derived using two complementary approaches. The PDF-based formulation expresses the metrics directly as integrals of the SNR PDF, $f_\gamma(x)$, providing a natural statistical interpretation and enabling the derivation of tractable closed-form and asymptotic results. The MGF-based formulation instead recasts the metrics in terms of the MGF, $M_\gamma(s)$, yielding mathematically equivalent expressions that are more amenable to efficient numerical evaluation via Gauss--Chebyshev quadrature (GCQ) \cite{Tellambura1996UnionBound,Tellambura2003MGF}. Together, the two formulations provide complementary analytical and computational perspectives. The two approaches are presented below.

\subsubsection{Performance Analysis Based on the PDF}
Given the PDF of the instantaneous SNR $\gamma$, the average BER of a maximum-likelihood (ML) detector over the fading channel is obtained by averaging the conditional (AWGN) error probability over $f_\gamma(x)$, yielding~\cite{4544952}
\begin{equation}
    \label{eq:prob_error}
    \mathrm{Pr}_{\mathrm{e}}
    =
    \int_0^{\infty}
    Q\!\left(a\sqrt{x}\right)
    f_{\gamma}(x)\,dx,
\end{equation}
where $Q(\cdot)$ denotes the Gaussian $Q$-function and $a$ is a modulation-dependent constant. The outage probability, defined as the probability that the instantaneous SNR falls below a prescribed threshold $\gamma_{\mathrm{thr}}$, follows directly from the CDF of $\gamma$~\cite{4544952}
\begin{equation}
\label{eq:out}
\mathrm{Pr}_{\mathrm{out}}
=
\int_{0}^{\gamma_{\mathrm{thr}}}
f_{\gamma}(x)\,dx
=
F_{\gamma}(\gamma_{\mathrm{thr}}),
\end{equation}
where $\gamma_{\mathrm{thr}}$ denotes the outage threshold. Finally, the ergodic capacity, defined as the expected value of the instantaneous channel capacity, is given by~\cite{4544952}
\begin{equation}
\label{eq:capacity}
C_{\mathrm{erg}}= \mathbb{E}_{\gamma}\!\left[\log_{2}(1+\gamma)\right] = \frac{1}{\ln(2)} \int_{0}^{\infty} \ln(1+x)\, f_{\gamma}(x)\,dx.
\end{equation}

\subsubsection{Performance Analysis Based on the MGF}
\label{subsec:MGFapp}
\paragraph{A Unified GCQ Rule for MGF-Based BER}
\label{subsec:MGFapp-BER}
For a wide class of binary and $M$-ary modulation schemes, the average BER over a fading channel can be written through the MGF of the instantaneous SNR $\gamma$, given in Appendix~\ref{app:Aver_BER}, via Craig's formulas~\cite{4544952}. All the resulting expressions are built from the single finite-limit integral
\begin{equation}
\label{eq:Idef}
    \mathcal{I}(g,\phi) \triangleq
    \frac{1}{\pi}\int_0^{\phi} M_\gamma\!\left(\frac{g}{\sin^2\theta}\right) d\theta,
    \qquad g>0,\ \phi\in(0,\tfrac{\pi}{2}].
\end{equation}
Evaluating \eqref{eq:Idef} in closed form is generally intractable once $M_\gamma(s)$ incorporates the compound path loss, fog, misalignment, and small-scale fading statistics of the channel model in~\eqref{eq:sys_model}--\eqref{MGdist}. We therefore state a numerically stable GCQ approximation of \eqref{eq:Idef} and specialize it to each modulation of interest.

\begin{lemma}
\label{lem:gcq_master}
For $g>0$, $\phi\in(0,\tfrac{\pi}{2}]$, $\lambda$-node GCQ with nodes $\theta_k=\tfrac{(2k-1)\pi}{2\lambda}$ and $M_\gamma(.)$ given in Appendix~\ref{app:Aver_BER}, the integral \eqref{eq:Idef} admits the approximation
\begin{equation}
\label{eq:gcq_general}
\mathcal{I}(g,\phi) =\frac{\phi}{2\lambda}\sum_{k=1}^{\lambda}\sin\theta_k\, M_\gamma\!\left(\frac{g}{\sin^2\!\big(\tfrac{\phi}{2}(1+\cos\theta_k)\big)}\right).
\end{equation}
In the special case $\phi=\tfrac{\pi}{2}$, the integrand is even under $u=\cos\theta$, and symmetrization yields the sharper form
\begin{equation}
\label{eq:gcq_half}\mathcal{I}(g,\tfrac{\pi}{2})=\frac{1}{2\lambda}\sum_{k=1}^{\lambda}M_\gamma\!\left(g\,\csc^2\theta_k\right).
\end{equation}
In both cases, the approximation error vanishes as $\lambda\to\infty$.
\end{lemma}
\begin{IEEEproof}
See Appendix~\ref{app:proof_lemma_gcq}.
\end{IEEEproof}

\noindent
Equations \eqref{eq:gcq_general}--\eqref{eq:gcq_half} express the BER using only evaluations of $M_\gamma(s)$ at $\lambda$ fixed real arguments, avoiding any closed-form integration or numerical integration routine. We now specialize them.

\paragraph*{Binary modulation}
For a wide class of binary schemes, the average BER is $\Pr_\mathrm{e}=\mathcal{I}(a^2/2,\pi/2)$, where $a$ is a modulation-dependent constant. Applying \eqref{eq:gcq_half} with $g=a^2/2$ gives
\begin{equation}
\label{eq:ber_gcq}
\mathrm{Pr}_{\mathrm{e}} = \frac{1}{2\lambda}\sum_{k=1}^{\lambda} M_\gamma\!\left(\frac{a^2}{2}\,\csc^2\theta_k\right),
\end{equation}
which covers, e.g., BPSK ($a=\sqrt{2}$) and BFSK ($a=1$).

\paragraph*{Square $M$-QAM}
For square $M$-QAM the conditional error probability involves both $Q$ and $Q^2$, giving~\cite{4544952}
\begin{equation}
\label{eq:ber_qam_pdf}
    \mathrm{Pr}_{\mathrm{e}}
    = \frac{4}{\log_2{M}}\int_0^{\infty}\!\Big[
        c_1\,Q\!\big(\sqrt{2g\,x}\big)
        - c_1^2\,Q^2\!\big(\sqrt{2g\,x}\big)
      \Big] f_\gamma(x)\,dx,
\end{equation}
with $c_1 \triangleq 1-\tfrac{1}{\sqrt{M}}$ and $g \triangleq \tfrac{3}{2(M-1)}$. Using the Craig representations of $Q$ and $Q^2$ (upper limits $\pi/2$ and $\pi/4$) and interchanging the order of integration, \eqref{eq:ber_qam_pdf} reduces exactly to
\begin{equation}
\label{eq:ber_qam_mgf}
    \mathrm{Pr}_{\mathrm{e}}
    = \frac{4}{\log_2 M}\Bigg[ c_1\,\mathcal{I}(g,\tfrac{\pi}{2})
    - c_1^2\,\mathcal{I}(g,\tfrac{\pi}{4})\Bigg].
\end{equation}
Applying the sharper rule \eqref{eq:gcq_half} to the first term and the general rule~\eqref{eq:gcq_general} with $\phi=\pi/4$ to the second yields
\begin{align}
\label{eq:ber_qam_gcq}
    \mathrm{Pr}_{\mathrm{e}} &=
     \frac{4}{\log_2 M}\Bigg[\frac{c_1}{2\lambda}\sum_{k=1}^{\lambda}
        M_\gamma\!\big(g\,\csc^2\theta_k\big)
    \notag\\&\quad- \frac{\pi c_1^2}{8\lambda}\sum_{k=1}^{\lambda}
        \sin\theta_k\,
        M_\gamma\!\left(\frac{g}{\sin^2\!\big(\tfrac{\pi}{8}(1+\cos\theta_k)\big)}\right)\Bigg],
\end{align}
with $\theta_k=\tfrac{(2k-1)\pi}{2\lambda}$. Expression~\eqref{eq:ber_qam_gcq} is exact in the limit $\lambda\to\infty$ for square constellations ($M=4,16,64,\dots$).

\paragraph{Outage Probability}
As an alternative to the PDF-based evaluation, we can obtain the outage probability $P_{\mathrm{out}} = P(\gamma < \gamma_{\mathrm{th}})$ from the MGF of the channel $h$, following~\cite {11195611}. Defining
\begin{equation*}
    \Delta \triangleq h - \sqrt{\gamma_{\mathrm{th}}/\Upsilon},
    \qquad
    M_{h}(s) \triangleq \mathbb{E}\!\left[e^{-sh}\right],
\end{equation*}
with $M_{h}(s)$ derived in Appendix~\ref{app:mgf_derivation}, the MGF of $\Delta$ is \(M_\Delta(s) = e^{\,s\sqrt{\gamma_{\mathrm{th}}/\Upsilon}}\, M_h(s).\)
The outage probability $P_{\mathrm{out}}$ is then given by~\cite[Eq.\,12]{11195611}
\begin{equation}
\label{eq:gauss_chebyshev}
        \resizebox{\columnwidth}{!}{$\displaystyle
    P_{\mathrm{out}}= \frac{1}{2\lambda} \sum_{k=1}^{\lambda}
    \Big\{ \Re\!\left[M_\Delta\big(c(1+j\tau_k)\big)\right]
    + \tau_k\, \Im\!\left[M_\Delta\big(c(1+j\tau_k)\big)\right] \Big\},$}
\end{equation}
where $c > 0$ lies in the ROC of $M_\Delta(s)$ and $\tau_k \triangleq \tan\!\left(\dfrac{(k-1/2)\pi}{\lambda}\right)$.

\paragraph{Ergodic Capacity}
\label{subsubsec:CapacityMGF}
Finally, we have the following result for the ergodic capacity.
\begin{lemma}
\label{lem:ergodic_cap}
The ergodic capacity of the considered THz link, $C_{\mathrm{erg}} \triangleq \mathbb{E}_\gamma\!\left[\log_2(1+\gamma)\right]$, is given in terms of the MGF $M_\gamma(s)$ by
\begin{equation}
\label{eq:cap_laguerre}
C_{\mathrm{erg}}
=
\frac{1}{\ln 2}\sum_{e=1}^{E} w_e\,\frac{1-M_\gamma(\xi_e)}{\xi_e} + R_E,
\end{equation}
where $\xi_e$ and $w_e$ are, respectively, the abscissas and weight factors of the $E$-th order Laguerre polynomial, tabulated in~\cite[Table 25.9]{abramowitz1965handbook}, and $R_E$ is the associated remainder, which vanishes as $E\rightarrow\infty$.
\end{lemma}
\begin{IEEEproof}
See Appendix~\ref{app:ergodic_cap}.
\end{IEEEproof}
\noindent 
As shown in Appendix~\ref{app:ergodic_cap}, \eqref{eq:cap_mgf} follows from expressing $C_{\mathrm{erg}}$ as an integral weighted exactly by $e^{-s}$, whose integrand is bounded and continuous over $[0,\infty)$. Because of the $I$-function representation of $M_\gamma(s)$, we cannot obtain a tractable closed-form evaluation of this integral directly; however, \eqref{eq:cap_laguerre} provides a simple quadrature-based finite-sum representation of the ergodic capacity via $E$-point Gauss--Laguerre quadrature.

\section{PDF-Based Performance Analysis}
\label{sec:perf_derivation}
We derive closed-form expressions for the average BER, outage probability, and ergodic capacity. To obtain further analytical insight, we develop a novel near-origin asymptotic expansion of the $I$-function (Appendix~\ref{app:asymptotic-proof}) and apply it to characterize the high-SNR regime ($\Upsilon\!\to\!\infty$). Because the argument of the $I$-function in \eqref{eq:ber_closed_form}, \eqref{eq:outage-sum}, and \eqref{eq:ergodic-capacity-sum} scales as $\Upsilon^{-1}$, it vanishes as the average SNR increases, allowing the proposed expansion to be applied directly. This yields simple closed-form high-SNR approximations for the average BER, outage probability, and ergodic capacity, revealing the dominant impairments and asymptotic scaling laws of the composite THz channel.
\subsection{Average BER}
\label{subsec:ber}
Substituting the PDF of $\gamma$ from~\eqref{eq:pdf_gamma} into~\eqref{eq:prob_error} and expressing the $I$-function via its Mellin--Barnes contour-integral representation, the average BER can be written as
\begin{align}
    \mathrm{Pr}_{\mathrm{e}} &= \sum_{i=1}^{K}\frac{\rho^2 z^{q}\alpha_i}{2\Upsilon^{\frac{\beta_i}{2}}\nu^{\beta_i}S_0^{\beta_i}}\, \underbrace{\int_0^\infty x^{\frac{\beta_i+s}{2}-1}\,Q(a\sqrt{x})\,dx}_{\mathcal{I}}\notag\\
    &\hspace{25mm}\times \frac{1}{2\pi j}\int_{\mathfrak{L}} \Psi_i(s)\left(\frac{\zeta_i}{S_0\sqrt{\Upsilon}\,\nu}\right)^{s}\!ds,\notag
\end{align}
where $\Psi_i(s)$ is defined in~\eqref{eq:PhiPHI} and the order of integration has already been interchanged. Evaluating $\mathcal{I}$ using the Mellin-transform identity of the Gaussian $Q$-function, $\int_0^\infty x^{\mu-1}Q(a\sqrt{x})\,dx =  \Gamma(\mu+\tfrac{1}{2})\,a^{-2\mu}/(2^{1-\mu}\sqrt{\pi}\mu)$ with $\mu = (\beta_i+s)/2$~\cite{prudnikov1986integrals}, and rewriting $2/(\beta_i+s)$ as $\Gamma({\tfrac{\beta_i+s}{2}})/\Gamma({\tfrac{\beta_i+s}{2}}+1)$ by using $\Gamma(1+u)=u\,\Gamma(u)$, so that both resulting Gamma functions can be absorbed into the contour integrand, yields
\begin{align}
    \mathrm{Pr}_{\mathrm{e}} &= \sum_{i=1}^{K}\frac{\rho^2 z^{q}\alpha_i}{2^{{2}-\tfrac{\beta_i}{2}}\sqrt{\pi}\,\Upsilon^{\frac{\beta_i}{2}}\nu^{\beta_i}S_0^{\beta_i}a^{\beta_i}}\,\notag\\&\hspace{25mm}\times \frac{1}{2\pi j}\int_{\mathfrak{L}} \!\!\Phi_i(s)\left(\frac{\sqrt{2}\,\zeta_i}{aS_0\sqrt{\Upsilon}\,\nu}\right)^{s}\!ds,\notag
\end{align}
where $\Phi_i(s) \triangleq \Psi_i(s)\,\Gamma(\tfrac{\beta_i+s+1}{2})\,\Gamma({\tfrac{\beta_i+s}{2}})/\Gamma({\tfrac{\beta_i+s}{2}}+1)$. Finally, recognizing this contour integral as an $I$-function of increased order\cite[Eq. 3.1]{rathie2012newgeneralizationgeneralizedhypergeometric}, gives the closed-form BER
\begin{align}
\label{eq:ber_closed_form}
    \mathrm{Pr}_{\mathrm{e}} = \sum_{i=1}^{K}\frac{\rho^2 z^{q}\alpha_i}{2^{{2}-\tfrac{\beta_i}{2}}\sqrt{\pi}\,\Upsilon^{\frac{\beta_i}{2 }}\nu^{\beta_i}S_0^{\beta_i}a^{\beta_i}}\, I_{4,4}^{3,2}\!\left[\left.\frac{\sqrt{2}\zeta_i}{aS_0\sqrt{\Upsilon}\,\nu}\right| \Xi_i\right],
\end{align}
where
\begin{align}
 &\Xi_i\triangleq\notag \\
 &\resizebox{\columnwidth}{!}{$\displaystyle
\begin{array}{c}
 (\tfrac{1}{2}-\tfrac{\beta_i}{2}, \tfrac{1}{2}, 1), (1-{\tfrac{\beta_i}{2}}, 1, 1),(1+\rho^2-\beta_i,\,1,\,1), (1+z-\beta_i, 1, q) \\
        (z-\beta_i,\,1,\,q), (\rho^2-\beta_i,\,1,\,1), (0,\,1,\,1), (-{\tfrac{\beta_i}{2}},\,1,\,1)
    \end{array}\!\!\!.$} \notag
\end{align}
\paragraph{High-SNR Asymptotic Analysis}
Applying Theorem~\ref{thm:main} of Appendix~\ref{app:asymptotic-proof} to \eqref{eq:ber_closed_form}, with $w_i=\sqrt{2}\,\zeta_i/(aS_0\sqrt{\Upsilon}\nu)\to0$ as $\Upsilon\to\infty$, comparing $\Xi_i$ to \eqref{eq:phi} gives \(c_i=\min\big(z-\beta_i,\;\rho^2-\beta_i,\;0\big),\) attained at $h_0(i)$, so $I(w_i)\approx K_{h_0,i}\,w_i^{c_i}(\ln(1/w_i))^{B_{h_0}-1}$ with $K_{h_0,i}=g_{h_0,0}/\Gamma(B_{h_0})$ ($\beta_{h_0}=1$ throughout), the log term present only if $h_0(i)=1$ (i.e., $B_{h_0}=q$). Substituting into~\eqref{eq:ber_closed_form}, we get:
\begin{equation}
{\mathrm{Pr}_{\mathrm{e}}}_{\Upsilon \to \infty}{\approx}\sum_{i=1}^{K}\Lambda_i'\,
\Upsilon^{-(\beta_i+c_i)/2}\big(\ln(1/w_i)\big)^{[q-1]\mathbf{1}\{h_0(i)=1\}},
\label{eq:ber-asymptotic}
\end{equation}
where
\begin{equation}
\Lambda_i'=\frac{\rho^2z^q\alpha_i K_{h_0,i}(\sqrt{2}\,\zeta_i)^{c_i}}
{2^{{2}-\tfrac{\beta_i}{2}}\sqrt{\pi}\,\nu^{\beta_i+c_i}S_0^{\beta_i+c_i}a^{(\beta_i+c_i)}}.\notag
\end{equation}
The indicator function $\mathbf{1}\{\cdot\}$ is $1$ if its condition is satisfied and $0$ otherwise. This conditionally assigns the exponent of the logarithmic term according to the value of $h_0(i)$.
\begin{remark}
Under the practical condition $z,\rho^2 > \beta_i\ \forall i$ (satisfied by the fading, fog, and misalignment parameters considered here), the minimum in $c_i$ is attained at $b_3=0$ with $B_{h_0}=1$, so the logarithmic factor in \eqref{eq:ber-asymptotic} vanishes and \eqref{eq:ber-asymptotic} reduces to the diversity-order expression ${\mathrm{Pr}_{\mathrm{e}}}_{\Upsilon \to \infty}{\approx}\sum_{i=1}^K \Lambda_i'\,\Upsilon^{-\beta_i/2}$, consistent with MGF-based approach in~\eqref{eq:BER_asymptotic}.
\end{remark}

\subsection{Outage Probability}
\label{subsec:outage}
The outage probability is defined as~\eqref{eq:out}, which requires the CDF of $\gamma$. Integrating the PDF in~\eqref{eq:pdf_gamma} and applying the change of variable $u=\sqrt{t}$, so that $t^{\frac{\beta_i}{2}-1}dt$ becomes $2u^{\beta_i-1}du$ (the resulting factor of $2$ canceling the $\nicefrac{1}{2}$ prefactor), gives
\begin{align}
    F_{\gamma}(y) &= \sum_{i=1}^{K}\frac{\rho^2 z^{q}\alpha_i}{\Upsilon^{\frac{\beta_i}{2}}\nu^{\beta_i}S_0^{\beta_i}}\int_0^{\sqrt{y}} u^{\beta_i-1}\, I_{2,3}^{3,0}\!\left[\left.\frac{\zeta_i u}{\sqrt{\Upsilon}\,\nu S_0}\right|\Theta_i\right] du.
\end{align}
Proceeding as in the BER derivation of Section~\ref{subsec:ber}, we express the $I$-function in its Mellin--Barnes form and interchange the order of integration, which yields
\begin{align}
    F_{\gamma}(y) =\sum_{i=1}^{K}\frac{\rho^2 z^{q}\alpha_i}{\Upsilon^{\frac{\beta_i}{2}}\nu^{\beta_i}S_0^{\beta_i}}&\, \underbrace{\int_0^{\sqrt{y}} u^{s+\beta_i-1}\,du}_{\mathcal{I}}\notag\\
    &\hspace{-10mm}\times \frac{1}{2\pi j}\int_{\mathfrak{L}} \Psi_i(s)\left(\frac{\zeta_i}{\sqrt{\Upsilon}\,\nu S_0}\right)^{s}\!ds,
\end{align}
where $\Psi_i(s)$ is defined in~\eqref{eq:PhiPHI}. Evaluating $\mathcal{I} = y^{\frac{s+\beta_i}{2}}/(s+\beta_i)$, and rewriting $1/(s+\beta_i)$ as $\Gamma(s+\beta_i)/\Gamma(s+\beta_i+1)$ so that both resulting Gamma functions can be absorbed into the contour integrand, gives
\begin{align}
    F_{\gamma}(y) &=\sum_{i=1}^{K}\frac{\rho^2 z^{q}\alpha_i}{\Upsilon^{\frac{\beta_i}{2}}\nu^{\beta_i}S_0^{\beta_i}}\, y^{\frac{\beta_i}{2}}\, \frac{1}{2\pi j}\int_{\mathfrak{L}} \Omega_i(s)\left(\frac{\sqrt{y}\,\zeta_i}{\sqrt{\Upsilon}\,\nu S_0}\right)^{s}\!ds,
\end{align}
where $\Omega_i(s) \triangleq \Psi_i(s)\,\Gamma(s+\beta_i)/\Gamma(s+\beta_i+1)$. Recognizing this contour integral as an $I$-function of increased order, the CDF of $\gamma$ follows as
\begin{equation}
\label{eq:cdf_gamma}
    F_{\gamma}(y) = \sum_{i=1}^{K}\frac{\rho^2 z^{q}\alpha_i}{\Upsilon^{\frac{\beta_i}{2}}\nu^{\beta_i}S_0^{\beta_i}}\, y^{\frac{\beta_i}{2}}\, I_{3,4}^{3,1}\!\left[\left.\frac{\sqrt{y}\,\zeta_i}{\sqrt{\Upsilon}\,\nu S_0}\right|\Lambda_i\right],
\end{equation}
where
\begin{equation}
    \Lambda_i \triangleq \begin{array}{c}
        (1-\beta_i,1,1),\,(1+\rho^2-\beta_i,1,1),\,(1+z-\beta_i,1,q) \\
        (0,1,1),\,(\rho^2-\beta_i,1,1),\,(z-\beta_i,1,q),\,(-\beta_i,1,1)
    \end{array}. \notag
\end{equation}
Finally, evaluating~\eqref{eq:cdf_gamma} at $y=\gamma_{\text{thr}}$ and substituting into~\eqref{eq:out} gives the closed-form outage probability
\begin{align}
\label{eq:outage-sum}
    \mathrm{Pr}_{\text{out}} = \sum_{i=1}^{K}\frac{\rho^2 z^{q}\alpha_i}{\Upsilon^{\frac{\beta_i}{2}}\nu^{\beta_i}S_0^{\beta_i}}\, \gamma_{\text{thr}}^{\frac{\beta_i}{2}}\, I_{3,4}^{3,1}\!\left[\left.\frac{\sqrt{\gamma_{\text{thr}}}\,\zeta_i}{\sqrt{\Upsilon}\,\nu S_0}\right|\Lambda_i\right].
\end{align}
\paragraph{High-SNR Asymptotic Analysis}
Applying Theorem~\ref{thm:main} of Appendix~\ref{app:asymptotic-proof} to \eqref{eq:outage-sum}, with $\omega_i=\sqrt{\gamma_{\text{thr}}}\,\zeta_i/(\sqrt{\Upsilon}\nu S_0)\to0$ as $\Upsilon\to\infty$, comparing $\Lambda_i$ to \eqref{eq:phi} gives \(c_i=\min\big(0,\;\rho^2-\beta_i,\;z-\beta_i\big),\) attained at $h_0(i)$, so $I(w_i)\approx K_{h_0,i}\,w_i^{c_i}(\ln(1/w_i))^{B_{h_0}-1}$ with $K_{h_0,i}=g_{h_0,0}/\Gamma(B_{h_0})$ ($\beta_{h_0}=1$ throughout), the log term present only if $h_0(i)=3$ (i.e., $B_{h_0}=q$). Substituting into~\eqref{eq:outage-sum}, we have:
\begin{equation}
\resizebox{\columnwidth}{!}{$\displaystyle
{\mathrm{Pr}_{\text{out}}}_{\Upsilon \to \infty}\approx\sum_{i=1}^{K}\Theta_i'\,
\Big(\frac{\gamma_{\text{thr}}}{\Upsilon}\Big)^{(\beta_i+c_i)/2}\big(\ln(1/w_i)\big)^{[q-1]\mathbf{1}\{h_0(i)=3\}},$}
\label{eq:outage-asymptotic}
\end{equation}
where 
\begin{equation}
\Theta_i'=\frac{\rho^2z^q\alpha_i K_{h_0,i}\zeta_i^{c_i}}
{\nu^{\beta_i+c_i}S_0^{\beta_i+c_i}}.
\label{eq:Theta-i}\notag
\end{equation}

\subsection{Ergodic Capacity}
\label{subsec:capacity}
The ergodic capacity, in bit/sec/Hz, is defined in~\eqref{eq:capacity}. Substituting the PDF of $\gamma$ from~\eqref{eq:pdf_gamma}, expressing $\ln(1+\gamma)$ in terms of Meijer's $G$-function as $\ln(1+\gamma) = G_{2,2}^{1,2}\!\left[\gamma\middle|\begin{smallmatrix}1,1\\1,0\end{smallmatrix}\right]$, and writing the $I$-function via its Mellin--Barnes representation gives
\begin{align}
    C_{\mathrm{erg}} &= \sum_{i=1}^{K}\frac{\rho^2 z^{q}\alpha_i}{2\ln(2)\,\Upsilon^{\frac{\beta_i}{2}}\nu^{\beta_i}S_0^{\beta_i}}\, \frac{1}{2\pi j}\int_{\mathfrak{L}} \Psi_i(s)\left(\frac{\zeta_i}{S_0\sqrt{\Upsilon}\,\nu}\right)^{s}\notag\\
    &\hspace{25mm}\times \underbrace{\int_0^\infty \gamma^{\frac{\beta_i+s}{2}-1}\, G_{2,2}^{1,2}\!\left[\gamma\middle|\begin{smallmatrix}1,1\\1,0\end{smallmatrix}\right] d\gamma}_{J(s)}\, ds,
\end{align}
where $\Psi_i(s)$ is defined below~\eqref{eq:f_hghfhm} and the order of integration has already been interchanged. Evaluating $J(s)$ using the standard Mellin transform $\int_0^\infty x^{\sigma-1} G_{2,2}^{1,2}\!\left[x\middle|\begin{smallmatrix}1,1\\1,0\end{smallmatrix}\right] dx = \Gamma(1+\sigma)\,\Gamma^2(-\sigma)/\Gamma(1-\sigma)$, with $\sigma=(\beta_i+s)/2$\cite[Eq. 07.34.21.0009.01]{wolframtg1}, gives
\begin{equation}
J(s) = \frac{\Gamma\!\left(1+\frac{\beta_i+s}{2}\right)\Gamma^2\!\left(-\frac{\beta_i+s}{2}\right)}{\Gamma\!\left(1-\frac{\beta_i+s}{2}\right)}.
\end{equation}
Absorbing $J(s)$ into the contour integrand and recognizing the resulting Mellin--Barnes integral as an $I$-function of increased order, the closed-form ergodic capacity follows as
\begin{align}
\label{eq:ergodic-capacity-sum}
C_{\mathrm{erg}} = \sum_{i=1}^{K}\frac{\rho^2 z^{q}\alpha_i}{2\ln(2)\,\Upsilon^{\frac{\beta_i}{2}}\nu^{\beta_i}S_0^{\beta_i}}\, I_{4,4}^{4,1}\!\left[\left.\frac{\zeta_i}{\sqrt{\Upsilon}\,\nu S_0}\right|\Sigma_i\right],
\end{align}
where
\begin{equation}
\resizebox{\columnwidth}{!}{$\displaystyle \Sigma_i \triangleq \begin{array}{c}(\!-\frac{\beta_i}{2},\frac12,1\!),(1\!+\!\rho^2\!-\!\beta_i,1,1),(1\!+\!z\!-\!\beta_i,1,q), (1\!-\!\frac{\beta_i}{2},\frac{1}{2},1\!) \\(-\frac{\beta_i}{2},\frac12,2),(0,1,1),(\rho^2-\beta_i,1,1),(z-\beta_i,1,q)\end{array}\!\!.$} \notag
\end{equation}
\paragraph{High-SNR Asymptotic Analysis}
Applying Theorem~\ref{thm:main} of Appendix~\ref{app:asymptotic-proof} to \eqref{eq:ergodic-capacity-sum}, with $\omega_i=\zeta_i/(\sqrt{\Upsilon}\nu S_0)\to0$ as $\Upsilon\to\infty$, comparing $\Sigma_i$ to \eqref{eq:phi} gives \(c_i=\min\big(-\beta_i,\,0,\,\rho^2-\beta_i,\,z-\beta_i\big)=-\beta_i,\) generically dominant since $\rho^2,z>0$, attained at $h_0=1$ with $\beta_{h_0}=\tfrac12$, $B_{h_0}=2$, so $I(w_i)\approx K_i\,w_i^{-\beta_i}\ln(1/w_i)$ with $K_i=g_i/\big((\tfrac12)^2\Gamma(2)\big)=4g_i$, and $g_i=\Gamma(\beta_i)/(\rho^2z^q)$ (via $\Gamma(1+x)=x\Gamma(x)$). Substituting into
\eqref{eq:ergodic-capacity-sum}, $w_i^{-\beta_i}$ cancels exactly against $\Upsilon^{\beta_i/2}\nu^{\beta_i}S_0^{\beta_i}$:
\begin{align}
{C_{\mathrm{erg}}}_{\Upsilon \to\infty}&\approx\log_2(\Upsilon)\sum_{i=1}^{K}\alpha_i\Gamma(\beta_i)\zeta_i^{-\beta_i} \notag\\&\hspace{20mm}+\frac{2}{\ln2}\sum_{i=1}^{K}\alpha_i\Gamma(\beta_i)\zeta_i^{-\beta_i}\ln\!\Big(\frac{\nu S_0}{\zeta_i}\Big).
\label{eq:erg-final}
\end{align}
As a special case, setting the fog to clear-air conditions
($\varphi\to0$) reduces the closed-form BER~\eqref{eq:ber_closed_form}, outage~\eqref{eq:outage-sum}, and ergodic capacity~\eqref{eq:ergodic-capacity-sum} derived above to the corresponding no-fog expressions of~\cite{10663782}, as shown in Appendix~\ref{app:nofog_reduction}; the present framework therefore strictly generalizes~\cite{10663782} by additionally incorporating random fog.
\begin{figure*}
\begin{align}
\label{eq:BER-MGF-closed}
\mathrm{Pr}_{\mathrm{e}} = \frac{1}{2\lambda}\sum_{k=1}^{\lambda}\sum_{i=1}^{K} \frac{2^{\tfrac{\beta_i}{2}-1}\rho^2 z^{q} \alpha_i}{(a\sqrt{\Upsilon}\nu S_0)^{\beta_i}}\sin^{\beta_i}\!\left(\frac{2k-1}{2\lambda}\pi\right) I_{3,3}^{3,1}\!{\left[\left.\frac{\sqrt{2}\,\zeta_i\,\sin\!\left(\frac{2k-1}{2\lambda}\pi\right)}{a\sqrt{\Upsilon}\,\nu\,S_0}\right| \hspace{-2.5mm}\begin{array}{c} (1-\frac{\beta_i}{2},\,\frac{1}{2},\,1),\! (1\!+\!\rho^2\!-\!\beta_i,\,1,\,1),\!(1\!+\!z\!-\!\beta_i,\,1,\,q) \\[2pt] (0,\,1,\,1),\ (\rho^2-\beta_i,\,1,\,1),\ (z-\beta_i,\,1,\,q) \end{array}\!\!\right]}
\end{align}
\rule{\textwidth}{0.4pt}
\begin{align}
\label{eq:outage-MGF-closed}
P_{\mathrm{out}} &= \frac{1}{2\lambda}\sum_{k=1}^{\lambda}\left\{\Re\!\left[e^{c(1+j\tau_k)\sqrt{\gamma_{\mathrm{th}}/\Upsilon}}\sum_{i=1}^{K}\alpha_i\Gamma(\beta_i)\zeta_i^{-\beta_i}\sum_{n=0}^{\infty}\frac{(\beta_i)_n(\rho^2)_n}{(\rho^2+1)_n\,n!}\left(\frac{-c(1+j\tau_k)\nu S_0}{\zeta_i}\right)^{n}\left(\frac{z}{z+n}\right)^{q}\right]\right.\notag\\ &\hspace{25mm}\left.+\tau_k\,\Im\!\left[e^{c(1+j\tau_k)\sqrt{\gamma_{\mathrm{th}}/\Upsilon}}\sum_{i=1}^{K}\alpha_i\Gamma(\beta_i)\zeta_i^{-\beta_i}\sum_{n=0}^{\infty}\frac{(\beta_i)_n(\rho^2)_n}{(\rho^2+1)_n\,n!}\left(\frac{-c(1+j\tau_k)\nu S_0}{\zeta_i}\right)^{n}\left(\frac{z}{z+n}\right)^{q}\right]\right\}
\end{align}
\rule{\textwidth}{0.4pt}
\begin{align}
\label{eq:cap_laguerre_full}
C_{\mathrm{erg}}
\!=&\frac{1}{\ln 2}\sum_{e=1}^{E} \frac{w_e}{\xi_e} \left[ \!1 -\! \sum_{i=1}^{K} \frac{\rho^2 z^{q} \alpha_i} {2\,\Upsilon^{\frac{\beta_i}{2}}\,\nu^{\beta_i}\,S_0^{\beta_i}}\; \xi_e^{-\frac{\beta_i}{2}} I_{3,3}^{3,1}\!\left[\left.\frac{\zeta_i}{\sqrt{\Upsilon}\,\nu\,S_0\,\sqrt{\xi_e}}\right|{\begin{array}{c}\!\!(1\!-\!\frac{\beta_i}{2},\,\frac{1}{2},\,1),\! (1\!+\!\rho^2\!-\!\beta_i,1,1),\! (1\!+\!z\!-\!\beta_i,\,1,\,q) \\[2pt](0,\,1,\,1),\ (\rho^2-\beta_i,\,1,\,1),\ (z-\beta_i,\,1,\,q) \end{array}} \!\!\!\right]\! \right]\!\!+\! R_E\!\! \end{align}
\rule{\textwidth}{0.4pt}
\end{figure*}

\section{MGF-Based Performance Analysis}
\label{sec:MGF-perf_derivation}
This section evaluates the performance metrics using the MGF-based approach developed in Section~\ref{subsec:MGFapp}. We derive closed-form and high-SNR asymptotic expressions for the considered performance metrics.

\subsection{Average BER}
Using the GCQ approach of Section~\ref{subsec:MGFapp}, the BER is first expressed in terms of the MGF of the instantaneous SNR, ${M}_{\gamma}(s)$, as given in~\eqref{eq:ber_gcq}, where ${M}_{\gamma}(s)$ is derived in Appendix~\ref{app:Aver_BER} and given by~\eqref{eq:mgf_gamma}. Finally, substituting~\eqref{eq:mgf_gamma} into~\eqref{eq:ber_gcq} yields the quadrature-based average BER expression in~\eqref{eq:BER-MGF-closed}.

\subsubsection{High-SNR Asymptotic Analysis}
\label{subsec:asymptotic}
To gain further insight, we derive a closed-form high-SNR approximation of \eqref{eq:BER-MGF-closed}. As $\Upsilon \to \infty$, the argument of the $I$-function in \eqref{eq:BER-MGF-closed} satisfies $\zeta_i \sin\!\left(\frac{2k-1}{2\lambda}\pi\right)/(a\sqrt{\Upsilon}\nu S_0) \to 0$. Invoking the small-argument expansion of the $I$-function given in Theorem~\ref{thm:main} (see Appendix~\ref{app:asymptotic-proof}), the dominant term corresponds to the smallest ratio $c = \min\{0,\rho^2-\beta_i,\,z-\beta_i\}/1 = 0$ among the lower parameter triples $(0,1,1)$, $(\rho^2-\beta_i,1,1)$, $(z-\beta_i,1,q)$, assuming $\rho^2>\beta_i$ and $z>\beta_i$. Since the associated $B_{h_0}=1$, the logarithmic factor vanishes and the $I$-function reduces to a constant,
\begin{equation}
    I_{3,3}^{3,1}[\cdot] \;\approx\; \frac{\Gamma\!\left(\frac{\beta_i}{2}\right)}{(\rho^2-\beta_i)(z-\beta_i)^{q}}, \qquad \Upsilon \to \infty,
    \label{eq:I_asymptotic}
\end{equation}
substituting \eqref{eq:I_asymptotic} into \eqref{eq:BER-MGF-closed} yields the high-SNR BER approximation
\begin{align}
{\mathrm{Pr}_{\mathrm{e}}}_{\Upsilon \to \infty}\approx \sum_{i=1}^{K}  &\frac{2^{\frac{\beta_i}{2}-1}\rho^2 z^{q}\alpha_i\,\Gamma\left(\frac{\beta_i}{2}\right)\Upsilon^{-\frac{\beta_i}{2}}}{(\rho^2-\beta_i)(z-\beta_i)^{q}(a\nu S_0)^{\beta_i}} \notag \\ &\hspace{15mm}\times\left[\frac{1}{2\lambda}\sum_{k=1}^{\lambda}\sin^{\beta_i}\left(\frac{2k-1}{2\lambda}\pi\right)\right],
\label{eq:BER_asymptotic}
\end{align}
expression~\eqref{eq:BER_asymptotic} shows that branch $i$ contributes a diversity order of $\beta_i/2$, yielding an overall SISO diversity order of $\frac{1}{2}\min_{1\le i\le K}\beta_i$, consistent with~\cite[Sec. V]{11362947}.
The diversity order $\tfrac{1}{2}\min_{1\le i\le K}\beta_i$ is governed solely by the smallest MG shape parameter and is independent of the fog $(q,\varphi)$ and misalignment $(\rho,S_0)$ parameters. Physically, $\beta_i$ controls how quickly the fading distribution vanishes in the deep-fade region, so the component with the smallest $\beta_i$ dominates the high-SNR error and outage behavior. Fog and misalignment do not alter this slope; they instead shift the performance curves horizontally, i.e., they affect the coding gain rather than the diversity order. This explains why, as observed in Section~\ref{sec:simulation_results}, increasing fog severity or pointing-error jitter displaces the BER and outage curves without changing their asymptotic slope, and why these impairments must be addressed through link-budget margin and mitigation (fog-adaptive coding, beam tracking) rather than through a diversity gain.

\subsection{Outage Probability}
Following the MGF-based formulation of Section~\ref{subsec:MGFapp}, the outage probability in~\eqref{eq:gauss_chebyshev} is obtained by adopting the approach of~\cite{11195611} together with the MGF of the channel gain $h$ derived in Appendix~\ref{app:mgf_derivation}. The resulting quadrature-based expression is presented in~\eqref{eq:outage-MGF-closed}.

\subsection{Ergodic Capacity}
\label{subsec:ergodic_capacity}
Starting from the MGF-based representation of the ergodic capacity in~\eqref{eq:cap_laguerre} and substituting the closed-form expression of $M_\gamma(s)$ derived in Appendix~\ref{app:Aver_BER}, the ergodic capacity is given by~\eqref{eq:cap_laguerre_full}. This yields a simple, quadrature-based finite sum whose accuracy is controlled by the quadrature order $E$.

\section{Simulation Results}
\label{sec:simulation_results}

The developed analytical framework is validated through Monte Carlo simulations configured with measurement-based THz channel parameters drawn from~\cite{11362947,papasotiriou2023outdoor}. Unless stated otherwise, the link operates at a carrier frequency $f = 0.142$~THz with bandwidth $B = 4$~GHz consistent with~\cite{11362947,10663782}, the noise power spectral density is set as $N_0 = k_B T B$, with system temperature $T = 300$~K and Boltzmann constant $k_B$. The transmit and receive antenna gains are set to $G_t = 0$~dBi and $G_r = 19$~dBi, respectively~\cite{11362947}. The molecular absorption coefficient $K_{\text{abs}}$ taken for the HITRAN model~\cite{9591285}. Due to page limitations, the numerical results focus on BPSK modulation; the square $M$-QAM expressions in~\eqref{eq:ber_qam_mgf}--\eqref{eq:ber_qam_gcq} are evaluated in exactly the same manner, requiring only the corresponding MGF evaluations. The transmit power $P_t$ is swept to generate the SNR range of interest. Each Monte Carlo point is averaged over $5\times10^{6}$ independent channel realizations to keep the standard error of the simulated metrics below $10^{-3}$. We characterize the small-scale fading component $h_f$ for outdoor propagation. For the outdoor case, $h_f$ follows the MG distribution of~\eqref{MGdist} with $K \in \{2,3\}$ components, whose scale, shape, and weight parameters $(\zeta_i,\beta_i,w_i)$ are fitted to outdoor THz measurements in~\cite{papasotiriou2023outdoor} and tabulated in~\cite[Table~I]{11362947}. 
\begin{table}[!t]
\centering
\caption{{Parameter configurations for MG.}}
\resizebox{\columnwidth}{!}{%
\begin{tabular}{c c c c c c}
\hline
$K$ & $w$ & $\beta$ & $\zeta$ & \textbf{Ref.} & \textbf{Configuration} \\
\hline
\multirow{2}{*}{K=2} & 0.67540627 & 15.2709327  & 0.069986341 & \multirow{2}{*}{Ref.~\cite{papasotiriou2023outdoor}}& \multirow{2}{*}{Config. 1}  \\
 & 0.32459373 & 4.417045104 & 0.153163953 &  \\
\hline
\multirow{3}{*}{K=3} & 0.536820771 & 11.86214023  & 0.073313171 & \multirow{3}{*}{Ref.~\cite{papasotiriou2023outdoor}}& \multirow{3}{*}{Config. 2} \\
 & 0.319060454 & 34.27672813 & 0.036198297 &  \\
 & 0.144118775 & 3.511663936 & 0.155541075 &  \\
\hline
\end{tabular}%
}
\label{tab:mg_params}
\end{table}
The parameter configurations used to generate MG results are reproduced in Table~\ref{tab:mg_params}\footnote{These parameters reflect the measurement conditions of~\cite{papasotiriou2023outdoor}; the derived expressions hold for arbitrary $K$ and $\{w_i,\beta_i,\zeta_i\}$, so other measured MG sets can be used directly.} Beam misalignment $h_m$ is modeled via the zero-boresight model~\eqref{eq:misalignment_pdf}, following the parameterization of~\cite{8610080,10663782}. The link distance is set based on the selected measurements on~\cite[Table~1]{papasotiriou2023outdoor}. The pointing-error jitter $\sigma_s$ is varied to control the misalignment severity $\rho$, with representative values $\sigma_s = 0.05$ (mild misalignment) and $\sigma_s = 0.1$ (severe misalignment)~\cite{10663782}, the no-misalignment case is recovered in the limit $\sigma_s \to 0$. The fog attenuation $h_g$ is modeled as in~\eqref{eq:fog_pdf}, with severity parameters $(q,\varphi)$ set according to~\cite{7500472}, as adopted in prior THz studies~\cite{badarneh2022thzfog,saeed2024thzdrone,bilgic2023dualhop}, $(q,\varphi) = (2.32,\,13.12)$ for light fog, $(5.49,\,12.06)$ for moderate fog, $(6,\,23)$ for thick fog.  Unless otherwise noted, moderate fog is used as the default condition in our simulations. For the numerical evaluation of the MGF-based performance metrics, the average BER in~\eqref{eq:ber_gcq} and the outage probability in~\eqref{eq:gauss_chebyshev} are computed via GCQ with $\lambda = 1024$ nodes, which we found sufficient to achieve negligible truncation error. The inner series in~\eqref{eq:outage-MGF-closed} is evaluated after applying the Pfaff transformation to any node violating $|s\nu S_0/\zeta_i|<1$, and is truncated at $N=250$ terms, beyond which the outage curves show no visible change. Similarly, the ergodic capacity in~\eqref{eq:cap_laguerre} is evaluated via $E$-point Gauss--Laguerre quadrature with $E = 10^4$ nodes and abscissas/weights from~\cite[Table~25.9]{abramowitz1965handbook}, beyond which the remainder term $R_E$ was found to be numerically negligible. These orders were selected by increasing each one until the computed metrics no longer changed, and the results were further verified to remain stable at higher orders, with negligible relative changes over all considered settings. All $I$-function instances are evaluated using the publicly available MATLAB implementation of~\cite{badarneh_ifunction_code}.
\begin{figure}[b!]
\centering
\includegraphics[width=0.5\textwidth]{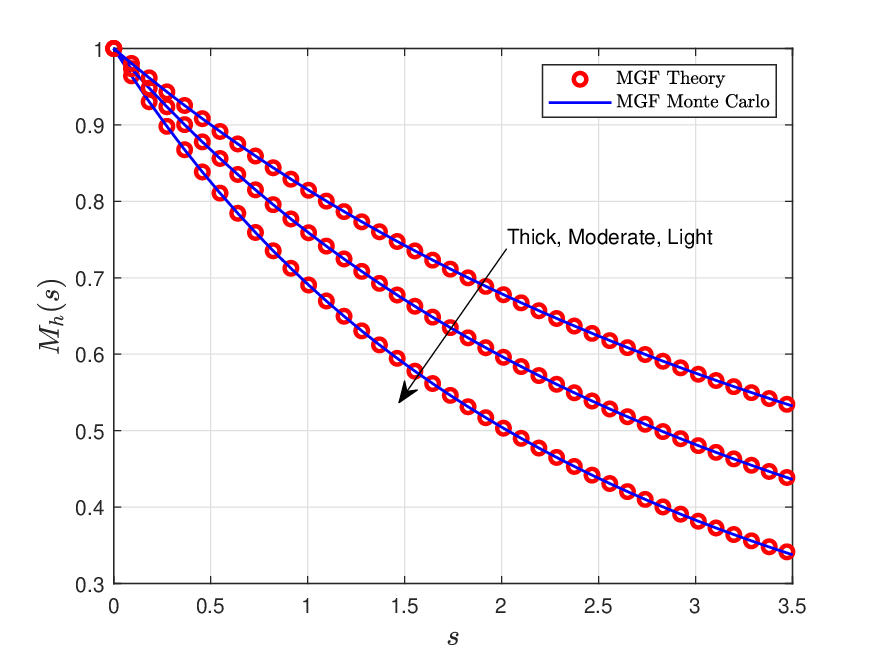}
\caption{Validation of the proposed MGF of $h$ in~\eqref{eq:app_mgf_final} for different fog levels.}
\label{fig:MGF_of_h}
\end{figure}
\begin{figure}[htbp!]
\centering
\includegraphics[width=0.5\textwidth]{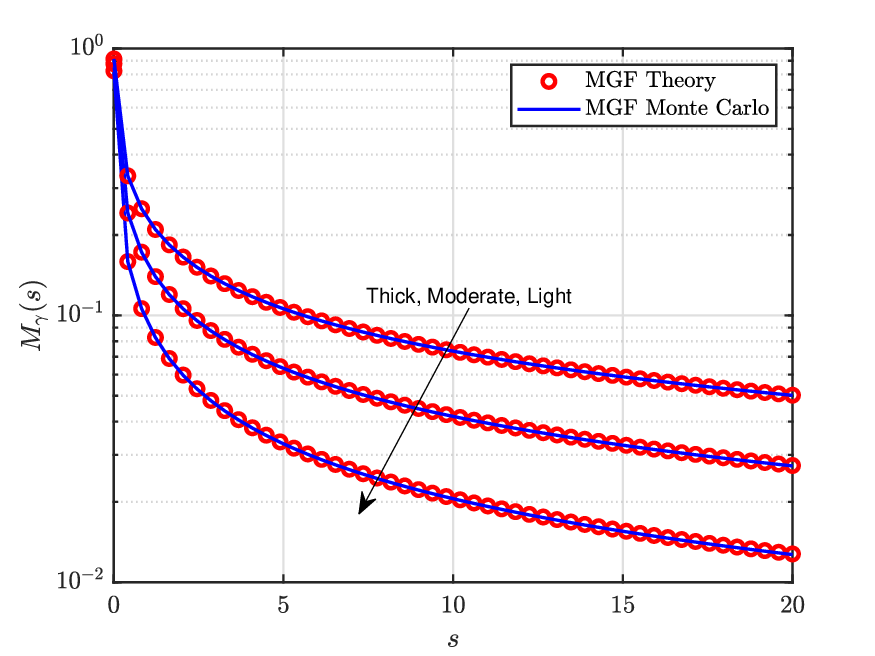}
\caption{Validation of the proposed MGF of SNR $\gamma$ in~\eqref{eq:mgf_gamma} for different fog levels}
\label{fig:MGF_of_SNR}
\end{figure}
\begin{figure}[htbp!]
\centering
\includegraphics[width=0.5\textwidth]{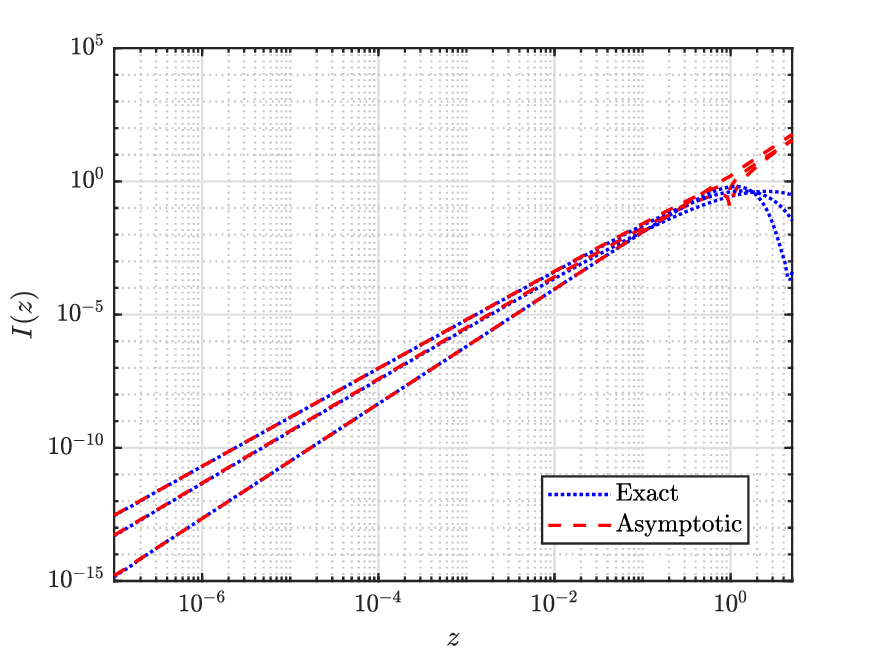}
\caption{Exact versus asymptotic $I$-function $I(z)$ as $z \to 0$, validating the asymptotic expansion derived in Appendix~\ref{app:asymptotic-proof}.}
\label{fig:AsymVsExact}
\end{figure}

Fig.~\ref{fig:MGF_of_h} validates the closed-form MGF of the overall channel gain $h$ in~\eqref{eq:app_mgf_final} against Monte Carlo simulations under thick, moderate, and light fog conditions. The analytical and simulated curves overlap almost exactly over $s$, confirming the correctness of the derived MGF. Fig.~\ref{fig:MGF_of_SNR} extends the validation to the MGF of the instantaneous SNR $\gamma$ in~\eqref{eq:mgf_gamma}. The theoretical and Monte Carlo curves remain in close agreement across two decades of $M_\gamma(s)$ on the log scale. This supports the accuracy of the MGF-based BER in~\eqref{eq:ber_gcq}, outage probability in~\eqref{eq:gauss_chebyshev}, and ergodic capacity in~\eqref{eq:cap_laguerre} expressions built on $M_\gamma(s)$.
Fig.~\ref{fig:AsymVsExact} compares the exact $I$-function against its asymptotic expansion from Appendix~\ref{app:asymptotic-proof} as $z \to 0$. The figure shows that the exact and asymptotic results match closely as $z$ decreases, becoming nearly indistinguishable for $z \lesssim 10^{-2}$, confirming the accuracy of the asymptotic expansion proposed in Appendix~\ref{app:asymptotic-proof}.
Quantitatively, across $z\in[10^{-6},10^{-2}]$ the relative error between the leading-order expansion and the exact $I$-function remains below $10^{-8}$, confirming that the approximation is essentially exact in the small-argument (high-SNR) regime in which it is applied.

\begin{figure*}[t!]
\vspace{-4mm}
\centering
\subfloat[Probability of error]{\label{fig:Pe_fog} \includegraphics[width=0.32\linewidth]{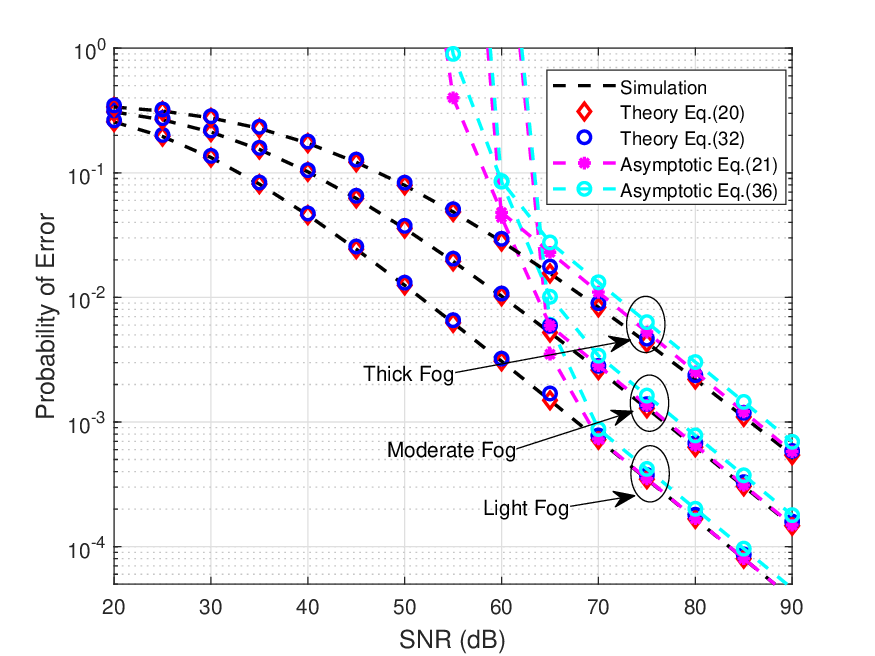}}%
\hfill
\subfloat[Outage probability]{\label{fig:outage_fog} \includegraphics[width=0.32\linewidth]{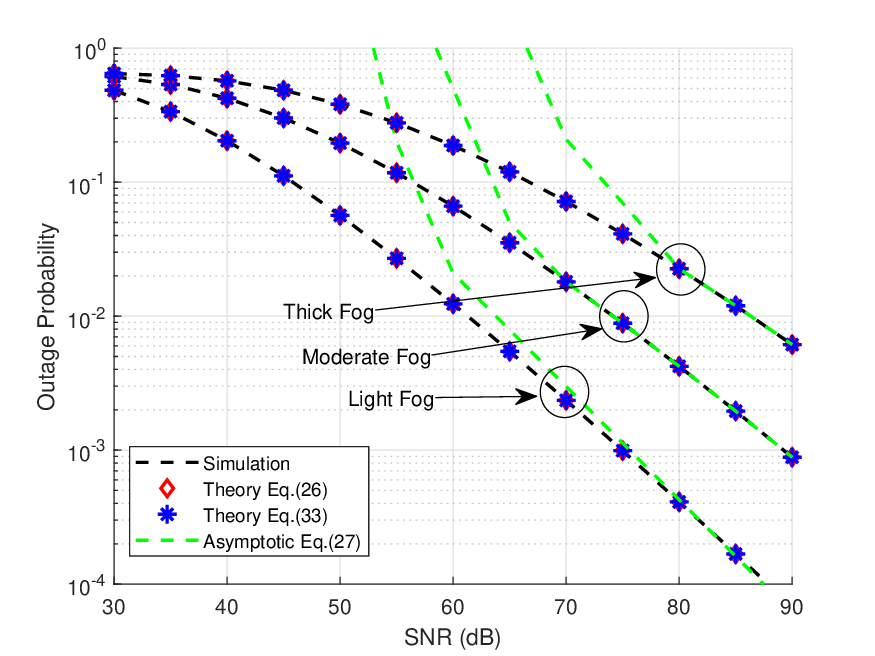}}%
\hfill
\subfloat[Ergodic capacity]{\label{fig:capacity_fog} \includegraphics[width=0.32\linewidth]{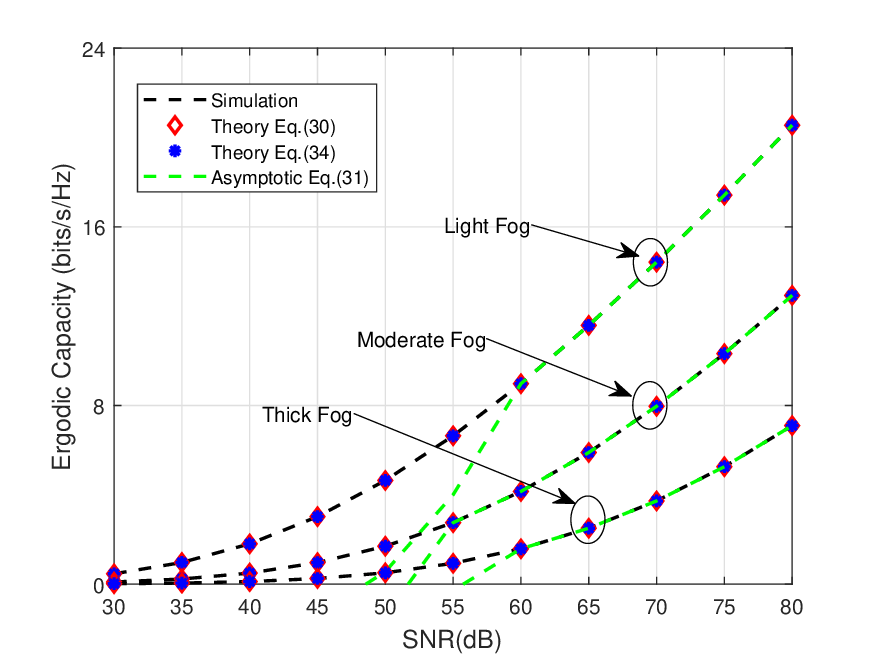}}%
\caption{Performance evaluation of outdoor THz link under BPSK modulation for different levels of fog.}%
\label{fig:vary_fog}
\end{figure*}

\begin{figure*}[t!]
\centering
\subfloat[Probability of error]{\label{fig:Pemisaligment} \includegraphics[width=0.32\linewidth]{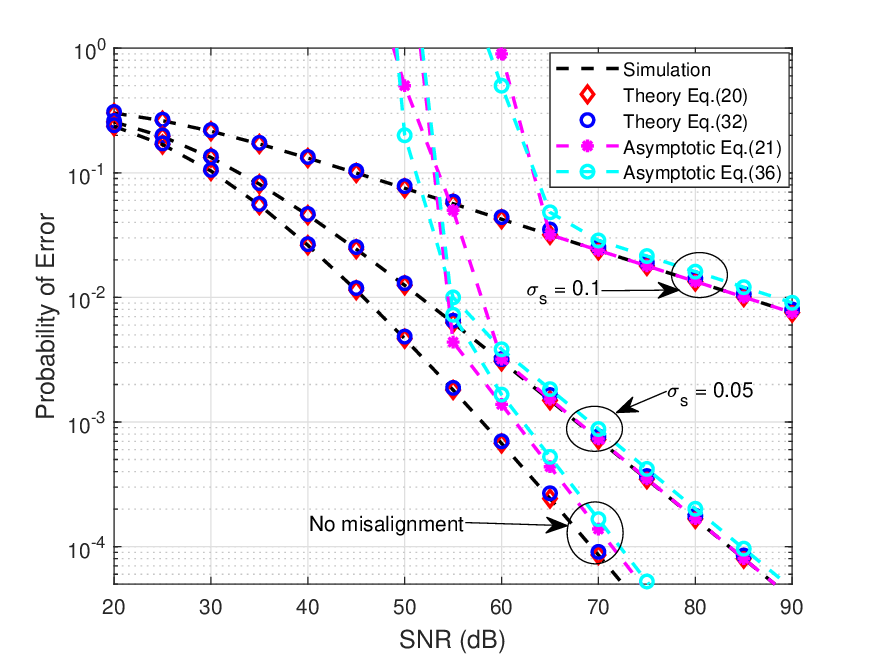}}%
\hfill
\subfloat[Outage probability]{\label{fig:outagemisaligment} \includegraphics[width=0.32\linewidth]{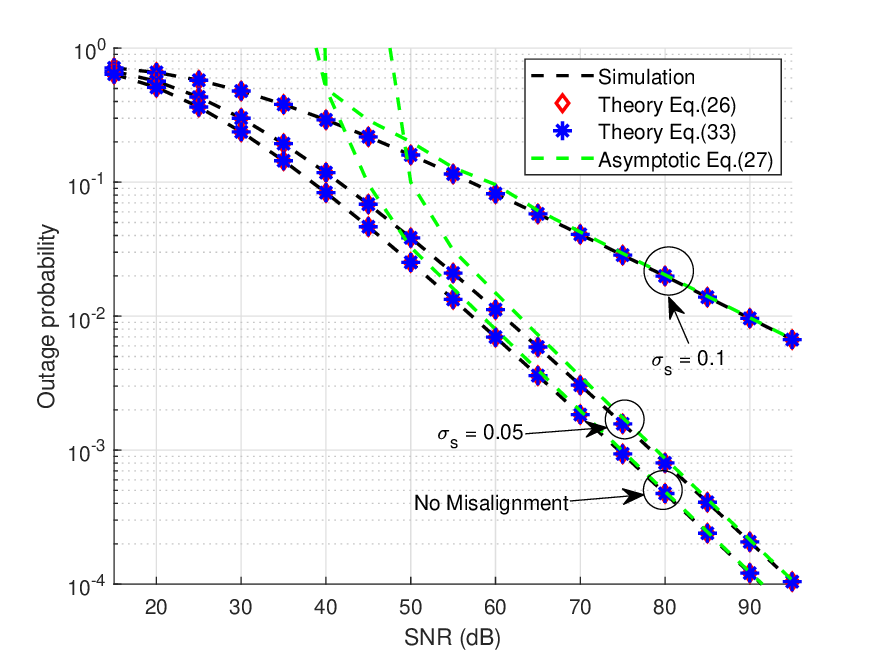}}%
\hfill
\subfloat[Ergodic capacity]{\label{fig:capacitymisaligment} \includegraphics[width=0.32\linewidth]{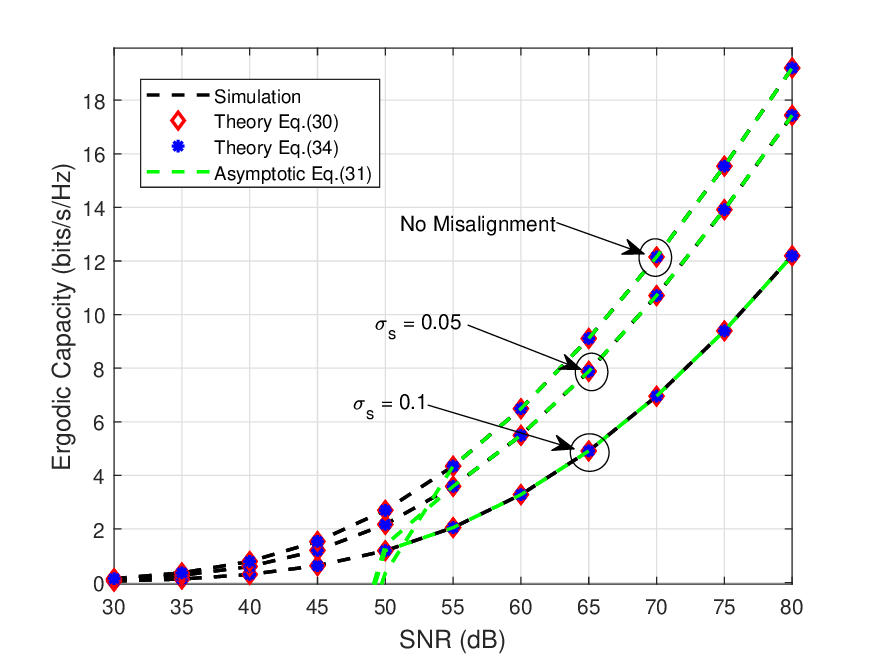}}%
\caption{Performance evaluation of outdoor THz link under BPSK modulation for different levels of Misalignment.}%
\label{fig:vary_misaligment}
\end{figure*}

Before discussing the individual subfigures in Fig.~\ref{fig:vary_fog} and~\ref{fig:vary_misaligment}, it is worth noting that the transient overshoot exhibited by the high-SNR asymptotic curves in the moderate-SNR region (roughly $45$--$65$~dB) is an expected consequence of using the MG distribution to model small-scale fading with THz measurement-based parameters\cite{papasotiriou2023outdoor}. A similar transient mismatch between the exact and asymptotic performance curves has been reported in~\cite{11362947,10663782}, which likewise adopt the MG model for THz links. This behavior stems from the underlying MG parameters $\{\zeta_i,\beta_i,w_i\}$ used in this work, which are fitted to outdoor THz channel measurements in~\cite{papasotiriou2023outdoor}, because the fitted gamma components differ noticeably in shape/scale across $i$, the leading term of the asymptotic expansion, governed by the smallest $\beta_i$, only dominates the summation defining $f_{h_f}(x)$ once the SNR is large enough to suppress the contribution of the remaining components. Below that cross-over SNR, the asymptotic expression can significantly over- or under-estimate the true metric before locking onto it at high SNR, exactly as observed in~\cite[Fig.~6, Fig~7]{11362947} and~\cite[Fig.~1]{10663782} and consistently reproduced for all three metrics (BER, outage, and ergodic capacity) in Figs.~\ref{fig:vary_fog} and~\ref{fig:vary_misaligment} below.

\subsection{Performance Under Varying Fog Levels}
Fig.~\ref{fig:vary_fog} reports the BER, outage probability, and ergodic capacity of the outdoor THz link under light, moderate, and thick fog. Across all three subfigures, the two theoretical curves, the PDF-based expressions in Eqs.~\eqref{eq:ber_closed_form}, \eqref{eq:outage-sum}, \eqref{eq:ergodic-capacity-sum} and the MGF-based expressions in Eqs.~\eqref{eq:BER-MGF-closed}, \eqref{eq:outage-MGF-closed}, \eqref{eq:cap_laguerre_full}, overlap each other and the simulated curve exactly, confirming that the two analytical routes are equivalent and that either can be used interchangeably depending on which admits an easier numerical evaluation for a given set of channel parameters.

Fig.~\ref{fig:Pe_fog} shows the average BER. The asymptotic expressions in Eqs.~\eqref{eq:ber-asymptotic} and~\eqref{eq:BER_asymptotic} follow the exact curves once SNR~$\gtrsim 70$~dB, but between roughly $50$ and $65$~dB they rise sharply above the exact curves before folding back down to rejoin them, consistent with the expected cross-over behavior discussed above. 
Regarding the effect of fog itself, at a fixed BER level the SNR required increases by roughly $7$--$10$~dB with each step in fog severity (light to moderate, and moderate to thick), so the total penalty of thick fog relative to light fog is on the order of $15$--$20$~dB, a sizeable margin that a link budget must reserve if reliable service is to be guaranteed regardless of weather.

Fig.~\ref{fig:outage_fog} shows the outage probability. The asymptotic expression in Eq.~\eqref{eq:outage-asymptotic} exhibits the same cross-over overshoot seen in Fig.~\ref{fig:Pe_fog}, spiking sharply upward for each fog level in the $50$--$65$~dB range before locking onto the exact curve beyond roughly SNR~$=65$--$70$~dB, which confirms that this transient mismatch is inherited from the MG model itself rather than being specific to the BER metric. As with the BER, the three fog levels remain clearly separated over the full SNR range, with roughly $10$--$12$~dB separating consecutive fog severities at a fixed outage level ($P_{out}$~$=10^{-2}$); outage-constrained designs (e.g., low-latency or automation-grade links) should therefore rely on the exact expression in Eq.~\eqref{eq:outage-sum} or~\eqref{eq:outage-MGF-closed} rather than the asymptotic one unless the link is guaranteed to operate well above the $65$--$70$~dB transition SNR.

Fig.~\ref{fig:capacity_fog} shows the ergodic capacity. The asymptotic expression in Eq.~\eqref{eq:erg-final} again shows the same cross-over behavior, here taking the form of a premature rise around SNR~$=45$--$60$~dB.  The asymptotic curve overshoots the true capacity, most visibly for light fog, before both curves converge and track each other closely from about SNR~$=65$~dB onward. Light fog reaching this cross-over at a lower nominal SNR than thick fog is consistent with the discussion above: less signal power is lost to begin with, so fewer, less-attenuated MG components dominate, and the asymptotic expression becomes valid earlier along the SNR axis. In terms of absolute performance, the capacity gap between fog levels widens rather than narrows as SNR increases. At SNR~$=70$~dB, the capacity under light fog is roughly double that under moderate fog and about four times that under thick fog. Because this gap is multiplicative, increasing transmit power alone shifts all three curves to the right without closing the relative gap between them. Thus, recovering the throughput lost to fog requires fog-adaptive modulation and coding, or additional spatial/frequency diversity, rather than a simple power increase.

\subsection{Performance Under Varying Misalignment Severity}Fig.~\ref{fig:vary_misaligment} presents the three performance metrics for perfect alignment and pointing-error jitter levels $\sigma_s\in\{0.05,0.1\}$. The PDF- and MGF-based expressions closely match the simulations in all cases, further validating the analysis.

Fig.~\ref{fig:Pemisaligment} shows the BER performance. As in the fog analysis, the asymptotic curves cross before converging to the exact results beyond approximately $\mathrm{SNR}=70$~dB. Misalignment imposes a particularly severe penalty: at $\Pr_{\mathrm{e}}=10^{-3}$, increasing $\sigma_s$ from zero to $0.05$ requires approximately $11$~dB of additional SNR, while $\sigma_s=0.1$ incurs a total penalty exceeding $30$~dB relative to perfect alignment. This penalty is substantially larger than that caused by the fog conditions considered in Fig.~\ref{fig:Pe_fog}.

Fig.~\ref{fig:outagemisaligment} shows that the outage curves remain close at low-to-moderate SNRs ($15$--$40$~dB) but separate sharply beyond approximately $55$--$60$~dB. The asymptotic expression in~\eqref{eq:outage-asymptotic} overshoots within this transition region before converging to the exact curves at high SNR. Similarly, in Fig.~\ref{fig:capacitymisaligment}, the asymptotic capacity in~\eqref{eq:erg-final} overshoots at approximately $45$--$55$~dB and converges beyond about $65$~dB. At $\mathrm{SNR}=70$~dB, the ergodic capacity decreases from approximately $12$~bits/s/Hz under perfect alignment to $10.5$ and $7$~bits/s/Hz for $\sigma_s=0.05$ and $0.1$, respectively. Overall, pointing-error jitter is more detrimental than fog attenuation over the parameter ranges considered.

Overall, the asymptotic expressions exhibit consistent crossover behavior across all three metrics and both impairments: they slightly overshoot the exact results at approximately $45$--$65$~dB before converging beyond $65$--$70$~dB. This behavior agrees with previous observations for MG fading~\cite{11362947,10663782} and measurement-based channel parameters~\cite{papasotiriou2023outdoor}. The asymptotic expressions therefore provide accurate high-SNR approximations, while these results identify the SNR range in which they are reliable.

The results also reveal distinct effects of the two impairments. Fog primarily introduces attenuation, producing an approximately uniform SNR shift as its severity increases. Beam misalignment, however, changes the effective fading distribution and causes more pronounced degradation in BER, ergodic capacity, and the high-reliability outage region. Because the misalignment penalty is generally comparable to or greater than the fog penalty, compensating through transmit power alone may be inefficient. Fog can be addressed through adaptive modulation and coding, power control, and spatial diversity, whereas misalignment requires accurate beam tracking, appropriately sized receiver apertures, or wider effective beams enabled by hybrid beamforming. By improving the pointing coefficient $\rho$ and reducing the effective jitter $\sigma_s$, these measures help preserve the diversity and capacity gains predicted by the proposed framework.

\section{Conclusion and Future Directions}
\label{sec:conclusion}
This paper developed a unified statistical framework for outdoor THz links that jointly captures free-space path loss, fog-induced attenuation, beam misalignment, and MG small-scale fading. By expressing the end-to-end SNR statistics, we derived closed-form PDF- and MGF-based expressions for the BER, outage probability, and ergodic capacity, and we evaluated the latter efficiently using Gauss--Chebyshev and Gauss--Laguerre quadrature to independently validate the PDF-based analysis. A key contribution is the derivation of a new near-origin asymptotic expansion of the $I$-function that applies directly to the composite channel and yields tractable high-SNR expressions for all three performance metrics. Monte Carlo simulations confirmed the accuracy of both the exact and asymptotic analyses over a wide range of fog levels and beam-misalignment conditions.
The analytical results also provide practical design insights. Fog attenuation primarily acts as a weather-dependent SNR penalty, whereas beam misalignment fundamentally reshapes the effective fading distribution, leading to greater degradation in BER and ergodic capacity, particularly in the high-reliability regime. These findings indicate that transmit-power margins alone cannot compensate for either impairment. Instead, robust outdoor THz systems should combine adaptive modulation and coding or spatial diversity with accurate beam tracking and pointing-error mitigation to combat severe fog and preserve diversity and capacity gains.

Beyond these results, the framework suggests several research directions. The most immediate is its extension to MIMO THz systems, which presents substantial analytical challenges: receive combining and spatial multiplexing involve sums or functions of composite \(I\)-function variates, beyond the present single-variate characterization; spatial and pointing-error correlation among closely spaced array elements couples the branch statistics, precluding a product-of-marginals treatment\cite{11802842}; and the eigenvalue distributions required for capacity and diversity analysis remain unavailable in closed form. Nevertheless, the proposed MGF formulation, which transforms sums into products, provides a natural starting point. A second direction is to replace the aperture-type zero-boresight pointing-error model with models for electronically steered phased arrays that account for array factors, element-wise phase errors, and beam-steering quantization~\cite{dabiri}. Moreover, incorporating broader atmospheric impairments, mobility-induced Doppler and time-varying misalignment, and multiuser interference would transform the present single-link characterization into a more comprehensive analytical framework for outdoor 6G THz networks.
Another promising direction is to extend the framework to reconfigurable antenna architectures such as wideband THz pinching-antenna systems (PASS), in which the antenna position can be adjusted to shorten the LoS path and counteract path loss, fog, and misalignment, opening the door to jointly optimizing antenna placement and link reliability under the composite channel~\cite{enad2026widebandterahertzpinchingantennasystems}.

\appendices
\counterwithin*{equation}{section}
\renewcommand\theequation{\thesection.\arabic{equation}}

\section{Proof of Lemma~\ref{lem:pdf}}
\label{app:proof_lemma1}
Since $h_m$ and $h_f$ are independent, the PDF of their product, $h_fh_m$, is given by~\cite[Appendix A]{10663782}
\begin{equation}
\label{PDF_hmhf}
    f_{h_f h_m}(x) = \rho^2 \sum_{i=1}^{K} \frac{\alpha_i x^{\beta_i-1}}{S_0^{\beta_i}}\, G_{1,2}^{2,0}\!\left(\left.\frac{\zeta_i x}{S_0}\right|\begin{array}{l} 1+\rho^2-\beta_i \\ \rho^2-\beta_i,\,0 \end{array}\right).
\end{equation}
We next derive the PDF of $h_gh_fh_m$ as
\begin{equation}
    f_{h_gh_fh_m}(x) = \int_x^\infty \frac{1}{y}\, f_{h_g}\!\left(\frac{x}{y}\right) f_{h_fh_m}(y)\, dy, \label{eq:hfhmhg}
\end{equation}
where $f_{h_g}(\cdot)$ and $f_{h_fh_m}(\cdot)$ are given in~\eqref{eq:fog_pdf} and~\eqref{PDF_hmhf}, respectively. Substituting these into~\eqref{eq:hfhmhg} gives
\begin{align}
    f_{h_gh_fh_m}(x) &= \frac{\rho^2 z^{q} x^{z-1}}{\Gamma(q)} \sum_{i=1}^{K}\frac{\alpha_i}{S_0^{\beta_i}} \int_x^\infty y^{\beta_i-z-1}\left[\ln\!\left(\frac{y}{x}\right)\right]^{q-1} \notag\\
    &\hspace{20mm}\times G_{1,2}^{2,0}\!\left(\left.\frac{\zeta_i y}{S_0}\right|\begin{array}{l} 1+\rho^2-\beta_i \\ \rho^2-\beta_i,\,0 \end{array}\right)dy,
\end{align}
writing the $G$-function in Mellin--Barnes form and reordering terms,
\begin{align}
    f_{h_gh_fh_m}(x) &= \frac{\rho^2 z^{q} x^{z-1}}{\Gamma(q)} \sum_{i=1}^{K}\!\!\frac{\alpha_i}{S_0^{\beta_i}}\underbrace{\int_x^\infty \!\!\!\!y^{s+\beta_i-z-1}\left[\ln\!\left(\frac{y}{x}\right)\!\right]^{q-1}\!\!dy}_{\mathcal{I}} \notag\\
    &\hspace{5mm}\times \frac{1}{2\pi j}\int_{\mathfrak{L}} \frac{\Gamma(\rho^2-\beta_i-s)\,\Gamma(-s)}{\Gamma(1+\rho^2-\beta_i-s)}\left(\frac{\zeta_i}{S_0}\right)^{s} ds,
\end{align}
applying the change of variable $t=\ln(y/x)$ to evaluate $\mathcal{I}$, and using the Gamma-function identity $\int_0^\infty t^{q-1}e^{-ct}dt = \Gamma(q)/c^q$~\cite{prudnikov1986integrals} together with the recurrence $\Gamma(1+u)=u\,\Gamma(u)$ to express $(z-s-\beta_i)^{-q}$ in terms of Gamma functions, $\mathcal{I}$ reduces to\cite{prudnikov1986integrals}
\begin{equation}
    \mathcal{I} = x^{s+\beta_i-z}\,\Gamma(q)\,\frac{\Gamma^q(z-s-\beta_i)}{\Gamma^q(1+z-s-\beta_i)},
\end{equation}
substituting $\mathcal{I}$ back and combining the Gamma terms with $x^{s}$ inside the contour integral yields
\begin{align}
    f_{h_gh_fh_m}(x) = \sum_{i=1}^{K}\frac{\rho^2 z^{q}\alpha_i}{S_0^{\beta_i}}\, x^{\beta_i-1}\, \frac{1}{2\pi j}\int_{\mathfrak{L}} \Psi_i(s)\left(\frac{x\zeta_i}{S_0}\right)^{s}\!ds,
\end{align}
where
\begin{equation}
    \Psi_i(s) \triangleq \dfrac{\Gamma^q(z-s-\beta_i)\,\Gamma(\rho^2-\beta_i-s)\,\Gamma(-s)}{\Gamma(1+\rho^2-\beta_i-s)\,\Gamma^q(1+z-s-\beta_i)} .   \label{eq:PhiPHI}
\end{equation}
Finally, recognizing the contour integral as the $I$-function according to~\cite[eq.~(3.1)]{rathie2012newgeneralizationgeneralizedhypergeometric}, the PDF of $h_gh_fh_m$ follows as
\begin{equation}
\label{eq:f_hghfhm}
    f_{h_gh_fh_m}(x) = \sum_{i=1}^{K}\frac{\rho^2 z^{q}\alpha_i}{S_0^{\beta_i}}\, x^{\beta_i-1}\, I_{2,3}^{3,0}\!\left[\left.\frac{\zeta_i x}{S_0}\right|\Theta_i\right],
\end{equation}
where 
\[
\Theta_i \triangleq \begin{array}{c} (1+\rho^2-\beta_i,1,1),\,(1+z-\beta_i,1,q) \\ (0,1,1),\,(\rho^2-\beta_i,1,1),\,(z-\beta_i,1,q) \end{array},
\]
scaling by $\nu$ gives the PDF of $|h|=\nu h_gh_mh_f$ as $f_{|h|}(x) = \nu^{-1}f_{h_gh_fh_m}(x/\nu)$, and applying the transformation $f_{|h|^2}(y) = (2\sqrt{y})^{-1}f_{|h|}(\sqrt{y})$ yields
\begin{equation}
\label{eq:f_h2}
    f_{|h|^2}(y) = \sum_{i=1}^{K}\frac{\rho^2 z^{q}\alpha_i}{2\,\nu^{\beta_i}S_0^{\beta_i}}\, y^{\frac{\beta_i}{2}-1}\, I_{2,3}^{3,0}\!\left[\left.\frac{\sqrt{y}\,\zeta_i}{\nu S_0}\right|\Theta_i\right].
\end{equation}
Applying the scaling $\gamma=\Upsilon|h|^2$ to~\eqref{eq:f_h2} yields the PDF of $\gamma$ stated in~\eqref{eq:pdf_gamma}, which completes the proof. \hfill $\blacksquare$

\section{Proof of the Small-\texorpdfstring{$z$}{z} Asymptotic Expansion of the \texorpdfstring{$I$}{I}-Function}
\label{app:asymptotic-proof}
The $I$-function \cite{rathie2012newgeneralizationgeneralizedhypergeometric} is defined for $z\neq0$ as the Mellin--Barnes
contour integral
\begin{equation}
\resizebox{\columnwidth}{!}{$\displaystyle
I^{m,n}_{p,q}\!\left[z \,\middle|\,
\begin{matrix}(a_1,\alpha_1,A_1),\dots,(a_p,\alpha_p,A_p)\\
(b_1,\beta_1,B_1),\dots,(b_q,\beta_q,B_q)\end{matrix}\right]
= \frac{1}{2\pi i}\int_{L}\varphi(s)\,z^{s}\,ds,$}
\label{eq:def}
\end{equation}
\begin{equation}
\varphi(s)=\frac{\displaystyle\prod_{j=1}^{m}\big[\Gamma(b_j-\beta_js)\big]^{B_j}
\prod_{j=1}^{n}\big[\Gamma(1-a_j+\alpha_js)\big]^{A_j}}
{\displaystyle\prod_{j=m+1}^{q}\big[\Gamma(1-b_j+\beta_js)\big]^{B_j}
\prod_{j=n+1}^{p}\big[\Gamma(a_j-\alpha_js)\big]^{A_j}},
\label{eq:phi}
\end{equation}
with $0\le m\le q$, $0\le n\le p$, $\alpha_j,\beta_j,A_j,B_j>0$, and $L$ a contour of type: the vertical line $\operatorname{Re}(s)=\sigma$ separating the singularities of $\prod_{j=1}^m[\Gamma(b_j-\beta_js)]^{B_j}$ (lying to the right of $L$) from those of $\prod_{j=1}^n[\Gamma(1-a_j+\alpha_js)]^{A_j}$ (lying to the left)~\cite[Sec.3]{rathie2012newgeneralizationgeneralizedhypergeometric}. Convergence of \eqref{eq:def} for $|z|<1$ on this contour is established in~\cite[Theorem~1]{rathie2012newgeneralizationgeneralizedhypergeometric}.
When the exponents $B_1,\dots,B_m$ are positive integers, the singularities of $\prod_{j=1}^m[\Gamma(b_j-\beta_js)]^{B_j}$ are poles. All previously reported near-origin asymptotics of the $I$-function, including~\cite[Eq.~(6.9)]{rathie2012newgeneralizationgeneralizedhypergeometric}, assume integer exponents and therefore reduce to a residue (pole) sum with pure power-law leading behavior $I(z)\sim z^{c}$. The non-integer fog exponent $q$ arising in the present composite channel makes the governing singularities branch points, which introduces the logarithmic factor $(\ln(1/z))^{B_{h_0}-1}$ in Theorem~\ref{thm:main} and places the problem outside the scope of existing results. We derive the corresponding result when $B_1,\dots, B_m$ are arbitrary positive reals, in which case these singularities are branch points rather than poles. Fix $h\in\{1,\dots,m\}$ and $r\in\{0,1,2,\dots\}$. The factor $\Gamma(b_h-\beta_hs)$ has a singularity at $s_{h,r}=(b_h+r)/\beta_h$. Substituting $s = s_{h,r}+\tau/\beta_h$ gives $b_h-\beta_hs=-r-\tau$.

\begin{lemma}[Local pole structure of $\Gamma$]\label{lem:localgamma}
As $\tau\to0$,
\begin{equation}
\Gamma(-r-\tau)=\frac{(-1)^{r+1}}{r!\,\tau}\Big(1+O(\tau)\Big).
\label{eq:localgamma}
\end{equation}
\end{lemma}
\begin{IEEEproof}
$\Gamma$ has a simple pole at $z=-r$ with residue $(-1)^r/r!$. Writing $z=-r-\tau$, the Laurent expansion about $z=-r$ gives $\Gamma(-r-\tau)=\dfrac{(-1)^r/r!}{-\tau}+O(1)=\dfrac{(-1)^{r+1}}{r!\,\tau}+O(1)$.
\end{IEEEproof}
\noindent
Consequently, for non-integer $B_h$,
\begin{equation}
\big[\Gamma(b_h-\beta_hs)\big]^{B_h}=\omega_{h,r}\,\tau^{-B_h}\big(1+O(\tau)\big),\label{eq:local-power}
\end{equation}
where $\tau^{-B_h}$ is multivalued with a branch point at $\tau=0$, and $\omega_{h,r}$ denotes the appropriate limit of $\big[(-1)^{r+1}/r!\big]^{B_h}=\frac{e^{i\pi(r+1)B_h}}{(r!)^{B_h}}$ under the branch of $[\,\cdot\,]^{B_h}$ obtained by continuous analytic continuation of $\Gamma(b_h-\beta_hs)^{B_h}$ from its value on $L$, around $s_{h,r}$, back to the deformed contour (Assumption~\ref{ass:branch}). This is precisely the source of Property of \cite[Sec.7.(vi)]{rathie2012newgeneralizationgeneralizedhypergeometric}: the $I$-function is, in general, many-valued with a branch point at $z=0$.

\begin{assumption}[Branch consistency]\label{ass:branch}
The branch cuts emanating from each $s_{h,r}$ do not cross $L$ or one another, and $\big[\Gamma(b_h-\beta_hs)\big]^{B_h}$ is single-valued on the region swept during contour deformation, in accordance with the non-coincidence condition of~\cite[Sec.3.(vii)]{rathie2012newgeneralizationgeneralizedhypergeometric} extended to the branch-point case.
\end{assumption}

\begin{lemma}[Hankel loop integral]\label{lem:hankel}
Let $\nu>0$ and $Y\in\mathbb{C}$ with $\operatorname{Re}(Y)<0$. Let $H$ be a Hankel contour looping once around $\tau=0$, oriented consistently with the rightward deformation of $L$ (which sweeps $\tau$ through an angular range centered opposite the classical Hankel convention). Then
\begin{align}
\frac{1}{2\pi i}\oint_{H}\tau^{-\nu}e^{\tau Y}\,d\tau&=-\frac{Y^{\nu-1}}{\Gamma(\nu)}, \qquad Y^{\nu-1}=|Y|^{\nu-1}e^{-i\pi(\nu-1)},\notag\\
&=-\frac{|Y|^{\nu-1}}{\Gamma(\nu)}e^{-i\pi(\nu-1)},
\label{eq:hankel}
\end{align}
with $Y^{\nu-1}$ evaluated at $\arg Y=-\pi$, as opposed to the principal $\arg Y=+\pi$. This orientation and branch reverse both the sign and the branch relative to the textbook formula $\frac{1}{2\pi i}\oint e^pp^{-\nu}dp=1/\Gamma(\nu)$ \cite[Sec.12.22]{Whittaker_Watson_1996}, and were fixed by requiring \eqref{eq:hankel} to reproduce the exact contour integral \eqref{eq:def}, consistent with the direction $L$ is deformed in Lemma~\ref{lem:deform}.
\end{lemma}
\begin{lemma}[Deformation of $L$]\label{lem:deform}
Under Assumption~\ref{ass:branch}, and using the decay estimate
\begin{equation}
\resizebox{\columnwidth}{!}{$\displaystyle
|\varphi(s)z^{s}|\approx C\,|t|^{-\nabla-\sigma\mu}
\exp\!\big[-t\arg z-\pi|t|\Delta/2\big],\qquad |t|\to\infty,$}
\label{eq:decay}
\end{equation}
established in \cite[Theorem~1]{rathie2012newgeneralizationgeneralizedhypergeometric} for $s=\sigma+it$ (valid regardless of whether $A_j, B_j$ are integers, since it follows only from the Stirling-type bound $|\Gamma(x+iy)|\approx(2\pi)^{1/2}e^{-\pi|y|/2}|y|^{x-1/2}$, $|y|\to\infty$), the contour $L$ may be deformed past the first $N$ singularities on each branch:
\begin{align}
\frac{1}{2\pi i}\int_L \varphi(s)z^s\,ds
&=\sum_{h=1}^{m}\sum_{r=0}^{N}\;\frac{1}{2\pi i}\oint_{H_{h,r}}\varphi(s)z^s\,ds
\;\notag\\&\hspace{20mm}+\;\frac{1}{2\pi i}\int_{L_N}\varphi(s)z^s\,ds,
\label{eq:deform}
\end{align}
where $H_{h,r}$ is a small Hankel loop enclosing only $s_{h,r}$ and its cut, and the remainder over $L_N$ (translated beyond $s_{h,N}$ for all $h$) vanishes faster than any retained term as $N\to\infty$.
\end{lemma}
\begin{IEEEproof}
Each $s_{h,r}$ is an isolated branch point under Assumption~\ref{ass:branch}, so the strip between $L$ and $L_N$ decomposes into $N+1$ small loops around the branch points/cuts plus a simply connected region on which $\varphi(s)z^s$ is single-valued and holomorphic; Cauchy's theorem applies there, and the two sides of each cut, traversed oppositely, reconstitute $\oint_{H_{h,r}}$. The connecting horizontal segments vanish as $|\operatorname{Im}(s)|\to\infty$ by \eqref{eq:decay} (a Jordan's-lemma-type argument), leaving \eqref{eq:deform}.
\end{IEEEproof}

\begin{theorem}[Small-$z$ asymptotic expansion]\label{thm:main}
Let $I(z)$ be given by \eqref{eq:def}--\eqref{eq:phi} and under Assumption~\ref{ass:branch}, with $B_1,\dots,B_m>0$ arbitrary. Then, for $0<|z|<1$, $|\arg z|<\pi$, as $z\to0$,
\begin{equation}
I(z)\;\approx\;\sum_{h=1}^{m}\sum_{r=0}^{\infty}\frac{\omega_{h,r}\,g_{h,r}}{\beta_h^{B_h}\,\Gamma(B_h)}\; z^{\,(b_h+r)/\beta_h}\,\big(\ln(1/z)\big)^{B_h-1}, \label{eq:main-series}
\end{equation}
where $g_{h,r}$ is the value at $s=s_{h,r}$ of every gamma factor of $\varphi$ other than $[\Gamma(b_h-\beta_hs)]^{B_h}$ (finite by Assumption~\ref{ass:branch}),
\begin{equation}
\resizebox{\columnwidth}{!}{$\displaystyle
g_{h,r}=\frac{\displaystyle\prod_{\substack{j=1\\j\neq h}}^{m}
\big[\Gamma(b_j-\beta_j s_{h,r})\big]^{B_j}
\prod_{j=1}^{n}\big[\Gamma(1-a_j+\alpha_j s_{h,r})\big]^{A_j}}
{\displaystyle\prod_{j=m+1}^{q}\big[\Gamma(1-b_j+\beta_j s_{h,r})\big]^{B_j}
\prod_{j=n+1}^{p}\big[\Gamma(a_j-\alpha_j s_{h,r})\big]^{A_j}}.$}
\label{eq:ghr}
\end{equation}
In particular, the leading term as $z\to0$ is
\begin{equation}
\,I(z)\;\approx\;K_{h_0}\;
z^{\,c}\,\big(\ln(1/z)\big)^{B_{h_0}-1}\,,
\qquad
K_{h_0}=\frac{g_{h_0,0}}{\beta_{h_0}^{B_{h_0}}\Gamma(B_{h_0})},
\label{eq:leading}
\end{equation}
where $c=\min_{1\le h\le m}\operatorname{Re}(b_h/\beta_h)$ and $h_0$ attains the minimum.
\end{theorem}

\begin{IEEEproof}
Let $N\to\infty$ in Lemma~\ref{lem:deform}; the remainder vanishes faster than any retained power, giving 
\begin{equation}
I(z)=\sum_{h=1}^{m}\sum_{r=0}^{\infty}
\frac{1}{2\pi i}\oint_{H_{h,r}}\varphi(s)z^{s}\,ds
\label{eq:sum-loops}
\end{equation}
as an asymptotic (Poincar\'e) expansion. Fix $h,r$ and substitute $s=s_{h,r}+\tau/\beta_h$, so $ds=d\tau/\beta_h$ and
\begin{equation}
z^{s}=z^{s_{h,r}}\exp\!\Big(\tfrac{\tau}{\beta_h}\ln z\Big)=z^{s_{h,r}}e^{\tau Y}, \qquad Y:=\frac{\ln z}{\beta_h}.
\end{equation}
For $0<|z|<1$ (principal branch of $\ln z$), $\operatorname{Re}(Y)<0$, matching Lemma~\ref{lem:hankel}. On the small loop $H_{h,r}$, every gamma factor other than $[\Gamma(b_h-\beta_hs)]^{B_h}$ is holomorphic (Assumption~\ref{ass:branch}) and may be replaced by $g_{h,r}$, up to $O(\tau)$ corrections contributing only to subleading terms (Remark~\ref{rem:higher}). Combining this with \eqref{eq:local-power} and Lemma~\ref{lem:hankel} with $\nu=B_h$,
\begin{align}
\frac{1}{2\pi i}\oint_{H_{h,r}}\!\!\!\!\!&\varphi(s)z^{s}ds
=\frac{g_{h,r}\omega_{h,r}z^{s_{h,r}}}{\beta_h}\cdot
\Big(-\frac{Y^{B_h-1}}{\Gamma(B_h)}\Big)+\cdots\notag\\
&=-\frac{g_{h,r}\omega_{h,r}}{\beta_h^{B_h}\Gamma(B_h)}
z^{s_{h,r}}|Y\beta_h|^{B_h-1}e^{-i\pi(B_h-1)}+\cdots
\end{align}
writing $|Y\beta_h|^{B_h-1}=(\ln(1/z))^{B_h-1}$ and substituting
$\omega_{h,r}=e^{i\pi(r+1)B_h}/(r!)^{B_h}$, the phase
factors combine as
\begin{equation}
-e^{i\pi(r+1)B_h}\cdot e^{-i\pi(B_h-1)}
=-e^{i\pi rB_h}e^{i\pi B_h}e^{-i\pi B_h}e^{i\pi}
=e^{i\pi rB_h}.\notag
\end{equation}
For the dominant term $r=0$ (since $z\rightarrow0$) this phase is exactly $1$, so all complex phase cancels and the coefficient is exactly real:
\begin{equation}
\frac{1}{2\pi i}\oint_{H_{h,0}}\varphi(s)z^{s}ds
=\frac{g_{h,0}}{\beta_h^{B_h}\Gamma(B_h)}z^{s_{h,0}}(\ln(1/z))^{B_h-1}+\cdots,
\label{eq:h0-term}
\end{equation}
Since $\operatorname{Re}(s_{h,r})=\operatorname{Re}(b_h/\beta_h)+r/\beta_h$ strictly increases in $r$, the term of smallest exponent ($r=0$, $h=h_0$) dominates all others as $z\to0$, giving \eqref{eq:leading}.
\end{IEEEproof}
\begin{remark}[Remainder order]
Retaining only the leading term in~\eqref{eq:leading} incurs an error of the order of the first neglected contribution, namely
\begin{align*}
\resizebox{\columnwidth}{!}{$\displaystyle
I(z)-K_{h_0}\,z^{c}\big(\ln(1/z)\big)^{B_{h_0}-1} = O\!\Big(z^{\,c'}\big(\ln(1/z)\big)^{B'-1}\Big),\qquad z\to0,$}
\end{align*}
where $(c',B')$ are the exponent and gamma-power associated with the next-smallest branch point $s_{h,r}$ in the ordered set. Because $\operatorname{Re}(s_{h,r})$ strictly increases in $r$, this remainder vanishes faster than the retained term, guaranteeing the validity of the
leading-order approximation as $z\to0$.
\end{remark}
\begin{remark}[Higher-order corrections]\label{rem:higher}
Retaining the $O(\tau)$ corrections to $g_{h,r}(s)$ and to \eqref{eq:localgamma} produces, for each $(h,r)$, a subseries in integer powers of $z^{1/\beta_h}$ multiplying $(\ln z)^{B_h-1-k}$, $k=0,1,2,\dots$, subordinate to \eqref{eq:leading} as $z\to0$.
\end{remark}

\begin{remark}[Integer-exponent consistency]
If $B_{h_0}\in\mathbb{Z}^{+}$, in particular $B_{h_0}=1$, the logarithmic factor in \eqref{eq:leading} collapses, $(\ln(1/z))^{B_{h_0}-1}=1$, and $I(z)\approx z^c$ recovers the power-law behavior of~\cite[Eq.~(6.9)]{rathie2012newgeneralizationgeneralizedhypergeometric}; in this case $s_{h_0,0}$ is a pole of order $B_{h_0}$ and $\oint_{H_{h_0,0}}$ reduces to $2\pi i\operatorname*{Res}_{s=s_{h_0,0}}$, recovering the classical residue-sum formula.
\end{remark}

\section{Derivation of the MGF of  Channel Gain \texorpdfstring{$h$}{h}}
\label{app:mgf_derivation}
We derive a closed-form series expression for the MGF of the overall gain $h = \nu h_g h_m h_f$,   Section~\ref{sec:system_model}, where $\nu \triangleq \sqrt{P_t G_t G_r}\,h_p$ is deterministic, and $h_g$, $h_m$, and $h_f$ are the mutually independent random variables representing fog attenuation, beam-misalignment fading, and small-scale fading, respectively. The MGF is defined as
\begin{equation}
M_h(s) \triangleq \mathbb{E}_{h}\left[e^{-sh}\right], \qquad \operatorname{Re}\{s\} \geq 0.\label{eq:app_mgf_def}
\end{equation}
Since $h_g$, $h_m$, and $h_f$ are statistically independent, and $\nu$ is a constant, \eqref{eq:app_mgf_def} can be evaluated by successive conditional expectations, as follows:
\begin{equation}
    M_h(s) = \mathbb{E}_{h_g}\Big\{\mathbb{E}_{h_m}\big\{\mathbb{E}_{h_f}\left[e^{-s\nu h_g h_m h_f}\right]\big\}\Big\}.
    \label{eq:app_mgf_nested}
\end{equation}
We evaluate \eqref{eq:app_mgf_nested} in three steps, averaging first over $h_f$, then over $h_m$, and finally over $h_g$. Firstly, we average over the Small-Scale Fading $h_f$. Let $u \triangleq s\nu h_g h_m$ for fixed $h_g$ and $h_m$. Using the MG PDF of $h_f$ in \eqref{MGdist}, the inner expectation is
\begin{align}
\mathbb{E}_{h_f}\left[e^{-u h_f}\right] &= \int_0^{\infty} e^{-ux} \sum_{i=1}^{K} \alpha_i x^{\beta_i - 1} e^{-\zeta_i x}\, dx \notag \\
&= \sum_{i=1}^{K} \alpha_i \int_0^{\infty} x^{\beta_i - 1} e^{-(\zeta_i + u)x}\, dx,\label{eq:app_step1_a}
\end{align}
applying the standard Gamma-function integral identity~\cite{prudnikov1986integrals},
\begin{equation}
\int_0^{\infty} x^{\beta - 1} e^{-px}\, dx = \Gamma(\beta)\, p^{-\beta}
\label{eq:app_gamma_id}
\end{equation}
to \eqref{eq:app_step1_a} with $p = \zeta_i + u$, we obtain
\begin{equation}
\mathbb{E}_{h_f}\left[e^{-u h_f}\right] = \sum_{i=1}^{K} \alpha_i \Gamma(\beta_i)\,\big(\zeta_i + u\big)^{-\beta_i}.
\label{eq:app_step1_result}
\end{equation}
Substituting $u = s\nu h_g h_m$ back into \eqref{eq:app_step1_result} yields
\begin{equation}
    \mathbb{E}_{h_f}\left[e^{-s\nu h_g h_m h_f}\right] = \sum_{i=1}^{K} \alpha_i \Gamma(\beta_i)\,\big(\zeta_i + s\nu h_g h_m\big)^{-\beta_i}.
    \label{eq:app_step1_final}
\end{equation}
Secondly, we average over the Beam-Misalignment fading $h_m$, substituting \eqref{eq:app_step1_final} into \eqref{eq:app_mgf_nested} and averaging over $h_m$, whose PDF is given in \eqref{eq:misalignment_pdf}, we obtain, for each fixed $h_g$,
\begin{align}
\mathbb{E}_{h_m}&\Big[\big(\zeta_i + s\nu h_g h_m\big)^{-\beta_i}\Big] \notag \\&= \frac{\rho^2}{S_0^{\rho^2}} \int_0^{S_0} t^{\rho^2 - 1} \big(\zeta_i + s\nu h_g t\big)^{-\beta_i}\, dt \notag \\&= \frac{\rho^2}{S_0^{\rho^2}} \zeta_i^{-\beta_i} \int_0^{S_0} t^{\rho^2 - 1} \left(1 + \frac{s\nu h_g}{\zeta_i} t\right)^{-\beta_i} dt.\label{eq:app_step2_a}
\end{align}
The integral in \eqref{eq:app_step2_a} is recognized as an Euler-type integral representation of the Gauss hypergeometric function~\cite{prudnikov1986integrals},
\begin{equation}
    \int_0^{c} t^{\mu - 1} (1+pt)^{-\nu}\, dt = \frac{c^{\mu}}{\mu}\, {}_2F_1(\nu, \mu; \mu+1; -pc),
    \label{eq:app_2f1_id}
\end{equation}
valid for $\mu > 0$ and $|\arg(1+pc)| < \pi$. Applying \eqref{eq:app_2f1_id} to \eqref{eq:app_step2_a} with $\mu = \rho^2$, $\nu = \beta_i$, $c = S_0$, and $p = s\nu h_g/\zeta_i$, and noting that $\rho^2 c^{\rho^2}/(S_0^{\rho^2} \rho^2)$ simplifies, we obtain
\begin{equation}
\resizebox{\columnwidth}{!}{$\displaystyle \mathbb{E}_{h_m}\Big[\big(\zeta_i + s\nu h_g h_m\big)^{-\beta_i}\Big] = \zeta_i^{-\beta_i}\, {}_2F_1\left(\beta_i, \rho^2; \rho^2+1; -\frac{s\nu S_0}{\zeta_i} h_g\right).$}\label{eq:app_step2_final}
\end{equation}
Therefore, after averaging over $h_m$, \eqref{eq:app_step1_final} becomes
\begin{align}
&\mathbb{E}_{h_m, h_f}\left[e^{-s\nu h_g h_m h_f}\right] = \notag\\&\sum_{i=1}^{K} \alpha_i \Gamma(\beta_i)\, \zeta_i^{-\beta_i}\, {}_2F_1\!\left(\beta_i, \rho^2; \rho^2+1; -\frac{s\nu S_0}{\zeta_i} h_g\right).\label{eq:app_step2_result}
\end{align}
To average \eqref{eq:app_step2_result} over $h_g$, we first expand the Gauss hypergeometric function as a power series~\cite{prudnikov1986integrals},
\begin{equation}
{}_2F_1(a,b;c;t) = \sum_{n=0}^{\infty} \frac{(a)_n (b)_n}{(c)_n\, n!}\, t^n, \qquad |t| < 1,\label{eq:app_2f1_series}
\end{equation}
where $(a)_n \triangleq a(a+1)\cdots(a+n-1) = \Gamma(a+n)/\Gamma(a)$ denotes the Pochhammer symbol. Applying \eqref{eq:app_2f1_series} to \eqref{eq:app_step2_result} with $a = \beta_i$, $b = \rho^2$, $c = \rho^2+1$, and $t = -s\nu S_0 h_g/\zeta_i$, we obtain
\begin{equation}
{}_2F_1\!\left(\!\!\beta_i, \rho^2; \rho^2\!+\!1\!; -\frac{s\nu S_0}{\zeta_i} h_g\!\!\right)\!\! =\! \sum_{n=0}^{\infty} \frac{(\beta_i)_n (\rho^2)_n}{(\rho^2+1)_n\, n!} \left(-\frac{s\nu S_0}{\zeta_i}\right)^{\!\!n} \!\!\!h_g^n. \label{eq:app_step3_a}
\end{equation}
Substituting \eqref{eq:app_step3_a} into \eqref{eq:app_step2_result} and taking the expectation over $h_g$ term-by-term, we require the $n$th raw moment of $h_g$, $\mathbb{E}[h_g^n]$. Using the PDF of $h_g$ in \eqref{eq:fog_pdf}, the $nth$ moment is
\begin{equation}
\mathbb{E}[h_g^n] = \frac{z^{q}}{\Gamma(q)} \int_0^1 x^{n+z-1} \left[\ln\left(\frac{1}{x}\right)\right]^{q-1} dx.
\label{eq:app_moment_a}
\end{equation}
Substituting $x = e^{-t}$, so that $dx = -e^{-t}\,dt$ and $\ln(1/x) = t$, the limits $x \in (0,1]$ map to $t \in [0,\infty)$, giving
\begin{equation}
\mathbb{E}[h_g^n] = \frac{z^{q}}{\Gamma(q)} \int_0^{\infty} t^{q-1} e^{-(n+z)t}\, dt.\label{eq:app_moment_b}
\end{equation}
Applying the Gamma-integral identity \eqref{eq:app_gamma_id} once more, with $\beta = q$ and $p = n+z$, yields the closed form
\begin{equation}
\mathbb{E}[h_g^n] = \frac{z^{q}}{\Gamma(q)} \cdot \frac{\Gamma(q)}{(n+z)^{q}} = \left(\frac{z}{z+n}\right)^{q}.\label{eq:app_moment_final}
\end{equation}
Substituting \eqref{eq:app_moment_final} into the term-by-term expectation of \eqref{eq:app_step3_a}, and then into \eqref{eq:app_step2_result}, we obtain the desired closed-form series expression for the MGF of the overall channel gain:
\begin{equation}
\resizebox{\columnwidth}{!}{$\displaystyle
M_h(s) = \sum_{i=1}^{K} \alpha_i \Gamma(\beta_i)\, \zeta_i^{-\beta_i} \sum_{n=0}^{\infty} \frac{(\beta_i)_n (\rho^2)_n \,z^q}{(\rho^2+1)_n\, n!\,(z+n)^q} \left(-\frac{s\nu S_0}{\zeta_i}\right)^{n}$}.
\label{eq:app_mgf_final}
\end{equation}
\textit{Verification:} as a consistency check,
at $s=0$, only the $n=0$ term of the inner series in \eqref{eq:app_mgf_final} survives, since $(-s\nu S_0/\zeta_i)^n = 0$ for $n \geq 1$. Recalling that $\alpha_i = w_i \zeta_i^{\beta_i}/\Gamma(\beta_i)$ from \eqref{MGdist}, we have $\alpha_i \Gamma(\beta_i)\zeta_i^{-\beta_i} = w_i$, so that \(M_h(0) = \sum_{i=1}^{K} w_i = 1,\) which correctly satisfies the normalization property $M_h(0) = \mathbb{E}[e^{0}] = 1$, confirming the validity of the derivation.

\textit{Convergence of the Series:} the hypergeometric series in \eqref{eq:app_2f1_series} converges absolutely for $|t| < 1$. Since $t = -s\nu S_0 h_g/\zeta_i$ and $h_g \in (0,1]$, the term-by-term expectation in \eqref{eq:app_mgf_final} converges provided
\begin{equation}
    \left|\frac{s\nu S_0}{\zeta_i}\right| < 1, \qquad \forall i \in \{1,\dots,K\}.
    \label{eq:app_convergence}
\end{equation}
For values of $s$ violating \eqref{eq:app_convergence}, a Pfaff transformation~\cite{prudnikov1986integrals},
\begin{equation}
    {}_2F_1(a,b;c;t) = (1-t)^{-a}\, {}_2F_1\!\left(a, c-b; c; \frac{t}{t-1}\right),
    \label{eq:app_pfaff}
\end{equation}
can be applied to \eqref{eq:app_step2_final} \emph{before} averaging over $h_g$, mapping the hypergeometric argument into the interval $(-1,0)$ for all $s > 0$ and restoring fast convergence of the resulting series. Alternatively, the double summation in \eqref{eq:app_mgf_final} may be evaluated numerically by truncating at a finite order $N$ with a bounded residual, or the expectation $\mathbb{E}_{h_g}\big[{}_2F_1(\cdot)\big]$ in \eqref{eq:app_step2_result} may be computed directly via Gauss--Laguerre quadrature after the substitution $x = e^{-t}$ introduced in \eqref{eq:app_moment_b}, which is numerically stable for all $s$. 
To evaluate the MGF-based outage expression~\eqref{eq:outage-MGF-closed}, the inner series is computed at the complex Gauss--Chebyshev nodes \(s=c(1+j\tau_k)\). For the parameters in Section~\ref{sec:simulation_results}, nodes satisfying \(\lvert s\nu S_0/\zeta_i\rvert\geq1\) are evaluated using the Pfaff transformation~\eqref{eq:app_pfaff}, which maps the hypergeometric argument to \((-1,0)\) and restores geometric convergence; all other nodes are evaluated directly. A truncation order of \(N=250\) yields stable outage probabilities across all quadrature nodes and the full range of SNR, fog, and misalignment conditions considered.

\section{MGF Derivation of the Instantaneous SNR \texorpdfstring{$\gamma$}{gamma}}
\label{app:Aver_BER}

\begin{lemma}\label{lem:mgf}
The MGF of the instantaneous SNR $\gamma$ in \eqref{eq:snr}, defined as $M_{\gamma}(s) \triangleq \mathbb{E}\!\left[e^{-s\gamma}\right] $, is given by
\begin{align}
\label{eq:mgf_gamma}
    &M_{\gamma}(s) = \sum_{i=1}^{K} \frac{\rho^2 z^{q} \alpha_i}{2\,\Upsilon^{\frac{\beta_i}{2}}\,\nu^{\beta_i}\,S_0^{\beta_i}}\; s^{-\frac{\beta_i}{2}} I_{3,3}^{3,1}\!\left[\left.\frac{\zeta_i}{\sqrt{\Upsilon}\,\nu\,S_0\,\sqrt{s}}\right| \right.\notag\\&\left.
    \begin{array}{c}
        \left(1-\frac{\beta_i}{2},\,\frac{1}{2},\,1\right),\ (1+\rho^2-\beta_i,\,1,\,1),\ (1+z-\beta_i,\,1,\,q) \\[2pt]
        (0,\,1,\,1),\ (\rho^2-\beta_i,\,1,\,1),\ (z-\beta_i,\,1,\,q)
    \end{array}
    \!\!\!\right]\!\!.
\end{align}
\end{lemma}

\begin{IEEEproof}Using the PDF of $\gamma$ from~\eqref{eq:pdf_gamma} yields
\begin{align}
\label{eq:mgf_step1}
    M_\gamma(s) = \sum_{i=1}^{K} \frac{\rho^2 z^{q} \alpha_i}{2\,\Upsilon^{\frac{\beta_i}{2}}\,\nu^{\beta_i}\,S_0^{\beta_i}}
    \!\!\int_0^\infty\!\!\! y^{\frac{\beta_i}{2}-1}\, e^{-sy}\,
    I_{2,3}^{3,0}\!\left[\omega_i \sqrt{y} \,\middle|\, \Delta_i \right] dy,
\end{align}
where, for brevity, $\omega_i \triangleq \dfrac{\zeta_i}{\sqrt{\Upsilon}\,\nu\,S_0}$ and $\Delta_i$ denotes the parameter list of the I-function in~\eqref{eq:mgf_gamma}. To evaluate~\eqref{eq:mgf_step1}, we invoke the Mellin--Barnes contour representation of the I-function~\cite{rathie2012newgeneralizationgeneralizedhypergeometric},
\begin{align}
\label{eq:MB_rep}
    I_{2,3}^{3,0}\!\left[\omega_i\sqrt{y}\,\middle|\,\Delta_i\right]
    = \frac{1}{2\pi j}\int_{\mathcal{L}} \Theta_i(\xi)\, \big(\omega_i\sqrt{y}\big)^{\xi}\, d\xi,
\end{align}
with the Mellin kernel
\begin{align}
\label{eq:kernel}
    \Theta_i(\xi) \triangleq \frac{\Gamma(-\xi)\,\Gamma(\rho^2-\beta_i-\xi)\,\Gamma^{q}(z-\beta_i-\xi)}
    {\Gamma(1+\rho^2-\beta_i-\xi)\,\Gamma^{q}(1+z-\beta_i-\xi)},
\end{align}
and $\mathcal{L}$ is an appropriate Bromwich-type contour separating the poles of the numerator Gamma functions in~\eqref{eq:kernel}. Substituting~\eqref{eq:MB_rep} into~\eqref{eq:mgf_step1} and interchanging the order of the $y$- and $\xi$-integrations (justified by absolute convergence of the resulting double integral within the region of convergence of $M_\gamma(s)$, i.e., $\mathrm{Re}(s)>0$) gives
\begin{align}
\label{eq:mgf_step2}
    M_\gamma(s) = \sum_{i=1}^{K} &\frac{\rho^2 z^{q} \alpha_i}{2\,\Upsilon^{\frac{\beta_i}{2}}\,\nu^{\beta_i}\,S_0^{\beta_i}}
    \notag\\&\hspace{-16mm}\times\frac{1}{2\pi j}\int_{\mathcal{L}} \Theta_i(\xi)\, \omega_i^{\xi}
    \underbrace{\left[\int_0^\infty y^{\frac{\beta_i}{2}-1+\frac{\xi}{2}} e^{-sy}\, dy\right]}_{\triangleq \mathcal{J}_i(\xi,s)}
    d\xi.
\end{align}
The inner integral $\mathcal{J}_i(\xi,s)$ is a standard Gamma-function integral\cite{prudnikov1986integrals},
\begin{align}
\label{eq:gamma_integral}
    \mathcal{J}_i(\xi,s) &= \int_0^\infty y^{\frac{\beta_i}{2}+\frac{\xi}{2}-1}\, e^{-sy}\, dy= \Gamma\!\big(\frac{\beta_i}{2}+\frac{\xi}{2}\big)\, s^{-(\frac{\beta_i}{2}+\frac{\xi}{2})},
\end{align}
which converges for $\mathrm{Re}\big(\frac{\beta_i}{2}+\frac{\xi}{2}\big)>0$ and $\mathrm{Re}(s)>0$, consistent with the contour $\mathcal{L}$ in~\eqref{eq:MB_rep}. Substituting~\eqref{eq:gamma_integral} into~\eqref{eq:mgf_step2} and separating the $s$-dependence that does not involve $\xi$,
\begin{align}
\label{eq:mgf_step3}
M_\gamma(s) = \sum_{i=1}^{K}& \frac{\rho^2 z^{q} \alpha_i}{2\,\Upsilon^{\frac{\beta_i}{2}}\,\nu^{\beta_i}\,S_0^{\beta_i}}\, s^{-\frac{\beta_i}{2}}\,
\frac{1}{2\pi j}\notag\\&\times\int_{\mathcal{L}} \Theta_i(\xi)\,\Gamma\!\left(\frac{\beta_i}{2}+\frac{\xi}{2}\right) \left(\frac{\omega_i}{\sqrt{s}}\right)^{\xi} d\xi,
\end{align}
The remaining task is to recognize the contour integral in~\eqref{eq:mgf_step3} as an I-function in the variable $\eta_i \triangleq \omega_i/\sqrt{s} = \zeta_i/(\sqrt{\Upsilon}\,\nu\,S_0\sqrt{s})$. To this end, we rewrite the extra Gamma factor introduced by~\eqref{eq:gamma_integral} in the canonical numerator form of the I-function,
\begin{align}
\label{eq:extra_gamma}
\Gamma\!\left(\frac{\beta_i}{2}+\frac{\xi}{2}\right) = \Gamma\!\left(1-\Big(1-\frac{\beta_i}{2}\Big)+\frac{1}{2}\,\xi\right).
\end{align}
Appending~\eqref{eq:extra_gamma} to the numerator of the kernel $\Theta_i(\xi)$ in~\eqref{eq:kernel} increases the numerator parameter count from $(m,n)=(3,0)$ to $(m,n)=(3,1)$ and the total upper-parameter count from $p=2$ to $p=3$, while leaving the denominator parameters unchanged. Consequently,
\begin{align}
\label{eq:mgf_step4}
    &\frac{1}{2\pi j}\int_{\mathcal{L}} \Theta_i(\xi)\,\Gamma\!\left(\frac{\beta_i}{2}+\frac{\xi}{2}\right)\eta_i^{\xi}\,d\xi
   = \notag\\ &I_{3,3}^{3,1}\!\left[\eta_i \,\middle|\!\!\!
    \begin{array}{c}
        (1\!-\!\frac{\beta_i}{2},\,\frac12,1),\ (1\!+\!\rho^2\!-\!\beta_i,1,1),\ (1+z-\beta_i,\,1,\,q)\\[2pt]
        (0,\,1,\,1),\ (\rho^2-\beta_i,\,1,\,1),\ (z-\beta_i,\,1,\,q)
    \end{array}
    \!\!\!\right]\!\!,
\end{align}
substituting~\eqref{eq:mgf_step4} back into~\eqref{eq:mgf_step3} and summing over the $K$ MG components yields~\eqref{eq:mgf_gamma}, which completes the proof.
\end{IEEEproof}

\begin{remark}
Equation~\eqref{eq:mgf_gamma} preserves the structure of the PDF in Lemma~\ref{lem:pdf}: the Laplace-transform operation introduces exactly one new numerator parameter, $\left(1-\tfrac{\beta_i}{2},\tfrac12,1\right)$, arising solely from the elementary Gamma-integral identity in~\eqref{eq:gamma_integral}, while the parameters governing the fog attenuation ($z,q$) and the pointing-error ($\rho^2$) are carried over unchanged. This confirms that the transform acts only on the power-law prefactor $y^{\beta_i/2-1}$ and not on the physical fading parameters themselves.
\end{remark}

\section{Proof of Lemma~\ref{lem:gcq_master} }
\label{app:proof_lemma_gcq}
 Consider $\mathcal{I}(g,\phi)$ in \eqref{eq:Idef}. Mapping $[0,\phi]$ onto $[-1,1]$ through the
affine substitution $\theta=\tfrac{\phi}{2}(u+1)$, $d\theta=\tfrac{\phi}{2}\,du$, gives
\begin{equation}
\label{eq:app_mapped}
    \mathcal{I}(g,\phi) = \frac{\phi}{2\pi}\int_{-1}^{1} F(u)\,du,
    \quad
    F(u) \triangleq M_\gamma\!\left(\frac{g}{\sin^2\!\big(\tfrac{\phi}{2}(u+1)\big)}\!\!\right).
\end{equation}
Inserting the Chebyshev weight explicitly and applying the $\lambda$-node GCQ rule of the first
kind, $\int_{-1}^1 h(u)/\sqrt{1-u^2}\,du \approx (\pi/\lambda)\sum_{k=1}^{\lambda}h(\cos\theta_k)$
with $\theta_k=(2k-1)\pi/2\lambda$, to $h(u)=F(u)\sqrt{1-u^2}$ and using
$\sqrt{1-\cos^2\theta_k}=\sin\theta_k$ yields \eqref{eq:gcq_general}.

For convergence, note that as $u\to-1$ the argument of $M_\gamma$ tends to infinity; since $M_\gamma(s)=\mathbb{E}[e^{-s\gamma}]\to 0$ super-polynomially as $s\to\infty$, the product $F(u)\sqrt{1-u^2}$ decays smoothly to zero at both endpoints and extends to a $C^\infty$ function on $[-1,1]$. The first-kind GCQ rule therefore converges, and the error vanishes as $\lambda\to\infty$.

\emph{Special case $\phi=\pi/2$:} here the substitution $u=\cos\theta$ gives directly
\begin{equation}
\label{eq:app_half}
    \mathcal{I}(g,\tfrac{\pi}{2}) = \frac{1}{\pi}\int_0^1
    \frac{\tilde{f}(u)}{\sqrt{1-u^2}}\,du,
    \quad
    \tilde{f}(u) \triangleq M_\gamma\!\left(\frac{g}{1-u^2}\right).
\end{equation}
Since $\tilde{f}(u)=\tilde{f}(-u)$, the integral is symmetrized as
$\tfrac{1}{2\pi}\int_{-1}^{1}\tilde{f}(u)/\sqrt{1-u^2}\,du$. Applying the same first-kind GCQ rule and using $1-\cos^2\theta_k=\sin^2\theta_k$ yields the sharper form \eqref{eq:gcq_half}. This exploits the even symmetry available only at $\phi=\pi/2$ and is therefore preferred whenever the upper limit equals $\pi/2$. \hfill $\blacksquare$

\section{Proof of Lemma~\ref{lem:ergodic_cap}}
\label{app:ergodic_cap}
The ergodic capacity is defined as $C_{\mathrm{erg}} = \mathbb{E}_\gamma\!\left[\log_2(1+\gamma)\right] = \frac{1}{\ln 2}\,\mathbb{E}_\gamma\!\left[\ln(1+\gamma)\right]$. Starting from the well-known integral representation of the logarithm~\cite{prudnikov1986integrals}
\begin{equation}
\label{eq:app_identity}
\ln(1+x) = \int_0^\infty \frac{e^{-s} - e^{-s(1+x)}}{s}\, ds, \qquad x\geq 0,
\end{equation}
setting $x=\gamma$ in~\eqref{eq:app_identity} and averaging over  $\gamma$ gives
\begin{equation}
\label{eq:app_step1}
    \mathbb{E}_\gamma\!\left[\ln(1+\gamma)\right]
    =
    \mathbb{E}_\gamma\!\left[\int_0^\infty \frac{e^{-s}-e^{-s(1+\gamma)}}{s}\,ds\right].
\end{equation}
Since the integrand in~\eqref{eq:app_step1} is nonnegative and bounded for $s>0$, Fubini's theorem permits interchanging the order of expectation and $s$-integration, yielding
\begin{equation}
\label{eq:app_step2}
    \mathbb{E}_\gamma\!\left[\ln(1+\gamma)\right]
    =
    \int_0^\infty \frac{1}{s}\,\mathbb{E}_\gamma\!\left[e^{-s}-e^{-s(1+\gamma)}\right] ds.
\end{equation}
Noting that $e^{-s(1+\gamma)} = e^{-s}\,e^{-s\gamma}$ and that $e^{-s}$ is deterministic with respect to $\gamma$, the expectation inside~\eqref{eq:app_step2} simplifies to
\begin{equation}
\label{eq:app_step3}
    \mathbb{E}_\gamma\!\left[e^{-s}-e^{-s(1+\gamma)}\right]
    =
    e^{-s}\Big(1-M_\gamma(s)\Big),
\end{equation}
where $M_\gamma(s) $ is the MGF of $\gamma$ given in Lemma~\ref{lem:mgf}. Substituting~\eqref{eq:app_step3} into~\eqref{eq:app_step2} and dividing by $\ln 2$ yields
\begin{equation}
\label{eq:cap_mgf}
    C_{\mathrm{erg}}
    =
    \frac{1}{\ln 2}\int_0^\infty \underbrace{\frac{1-M_\gamma(s)}{s}}_{\triangleq\,\phi(s)}\, e^{-s}\, ds.
\end{equation}
We now examine  $\phi(s)$ to establish that~\eqref{eq:cap_mgf} is well suited to Gauss--Laguerre quadrature, whose weight function is precisely $e^{-s}$. The apparent singularity at $s=0$ is removable. Because  $M_\gamma(s) = 1 - s\,\mathbb{E}[\gamma] + \mathcal{O}(s^2), \; s\rightarrow 0,$
it follows that
\begin{equation}
\label{eq:phi_limit_zero}
    \lim_{s\rightarrow 0}\phi(s) = \mathbb{E}[\gamma],
\end{equation}
which is finite.

\textit{Behavior as $s\rightarrow\infty$:} Since $0\leq M_\gamma(s)\leq 1$ for all $s\geq0$, it follows immediately that
\begin{equation}
\label{eq:phi_bound}
    0 < \phi(s) = \frac{1-M_\gamma(s)}{s} \leq \frac{1}{s}\,\mathbb{E}[\gamma], \qquad \forall s>0,
\end{equation}
so $\phi(s)$ is bounded on $(0,\infty)$ and vanishes as $s\rightarrow\infty$. Combining~\eqref{eq:phi_limit_zero} and~\eqref{eq:phi_bound}, $\phi(s)$ is a bounded, continuous, and infinitely differentiable function on $[0,\infty)$. Consequently,~\eqref{eq:cap_mgf} is easy to compute, and, in particular, it admits the classical $E$-point Gauss--Laguerre quadrature~\cite[eq. 25.4.45]{abramowitz1965handbook}
\begin{align}
\label{eq:cap_laguerret}
    C_{\mathrm{erg}}
    &\!=\!
    \frac{1}{\ln 2}\!\sum_{e=1}^{E}\! w_e\,\phi(\xi_e)\! +\! R_E
    \!=\!\frac{1}{\ln 2}\!\sum_{e=1}^{E} \!w_e\,\frac{\!1\!-\!M_\gamma(\xi_e)}{\xi_e} \!+\! R_E,
\end{align}
where $\xi_e$ and $w_e$ are, respectively, the abscissas and weight factors of the $E$-th order Laguerre polynomial, tabulated in~\cite[Table 25.9]{abramowitz1965handbook}, and $R_E$ is the associated remainder, which vanishes as $E\rightarrow\infty$. Equation~\eqref{eq:cap_laguerret} provides a simple and efficient quadrature-based numerical evaluation method for the ergodic capacity, completing the proof. \hfill $\blacksquare$

\section{Reduction to the No-Fog Special Case\texorpdfstring{~\cite{10663782}}{}} 
\label{app:nofog_reduction}

This appendix shows that the proposed framework contains the no-fog outdoor THz model of~\cite{10663782} (path loss, misalignment, and MG fading) as a special case. The fog gain $h_g\in(0,1]$ in~\eqref{eq:fog_pdf} has scale $z=4.343/(\varphi d)$; a clear-air link ($\varphi\to0$) gives $z\to\infty$, for which $\mathbb{E}[h_g^n]=(z/(z+n))^{q}\to1$, so $h_g\to1$ and $h=\nu h_m h_f$ as in~\cite{10663782}, with the two notations related by $\sqrt{P_t}\,|h_l|\leftrightarrow\nu$. The fog enters the $I$-function only through the triples $(1+z-\beta_i,1,q)$ and $(z-\beta_i,1,q)$ and the prefactor $z^{q}$, which form the ratio $z^{q}/(z-s-\beta_i)^{q}\to1$ as $z\to\infty$; these cancel, all remaining exponents equal unity, and each $I$-function collapses to a Fox~$H$-function.

\emph{(i) Average BER:} Applying $z\to\infty$ to~\eqref{eq:ber_closed_form}, the
two fog triples in $\Xi_i$ and the $z^{q}$ prefactor cancel, and the order drops
from $I_{4,4}^{3,2}$ to $H_{3,3}^{2,2}$, giving
\begin{align}
\mathrm{Pr}_{\mathrm{e}}=&\frac{\rho^2}{4\sqrt{\pi}}\sum_{i=1}^{K}
\frac{\alpha_i}{a^{\beta_i}\nu^{\beta_i}S_0^{\beta_i}}
\Big(\frac{2}{\Upsilon}\Big)^{\!\frac{\beta_i}{2}}
\notag\\&\hspace{-7mm}\times H_{3,3}^{2,2}\!\left[\frac{\sqrt{2}\,\zeta_i}{a\,\sqrt{\Upsilon}\,\nu S_0}\,\middle|\,\!\!\!
\begin{array}{c}
        (1-\frac{\beta_i}{2},1),(\frac{1-\beta_i}{2},\frac12),(1+\rho^2-\beta_i,1) \\
       (\rho^2-\beta_i,1),(0,1),(\frac{-\beta_i}{2},\frac12)
    \end{array}\!\!\!\!
\right],
\end{align}
which coincides with~\cite[Eq.~(11)]{10663782}. The only apparent difference lies in the SNR normalization: \cite{10663782} defines the instantaneous SNR as $\gamma=E_sP_t|h|^2/N_0$ with the deterministic gain collected in $|h_l|$ and $P_t$ written explicitly, whereas here $\gamma=\Upsilon|h|^2$ with $\Upsilon=E_s/N_0$ and the deterministic gain absorbed into $\nu$. 

\emph{(ii) Outage probability:} Applying $z\to\infty$ to~\eqref{eq:outage-sum},
$\Lambda_i$ loses its two fog triples and the order drops from $I_{3,4}^{3,1}$ to $H_{2,3}^{2,1}$, giving
\begin{align}
\mathrm{Pr}_{\mathrm{out}}=&\sum_{i=1}^{K}
\frac{\rho^2\alpha_i\,\gamma_{\mathrm{thr}}^{\frac{\beta_i}{2}}}
{\nu^{\beta_i}S_0^{\beta_i}\,\Upsilon^{\frac{\beta_i}{2}}}
\notag\\&\times H_{2,3}^{2,1}\!\left[\frac{\zeta_i\sqrt{\gamma_{\mathrm{thr}}}}{\sqrt{\Upsilon}\,\nu S_0}\,\middle|\,
\begin{array}{c}(1-\beta_i,1),(1+\rho^2-\beta_i,1)\\
(\rho^2-\beta_i,1),(0,1),(-\beta_i,1)\end{array}
\right],
\end{align}
which matches~\cite[Eq.~(13)]{10663782} term-by-term under the same correspondence.

\emph{(iii) Ergodic capacity:} Setting $z\to\infty$
in~\eqref{eq:ergodic-capacity-sum} removes the two fog triples from $\Sigma_i$ and the $z^{q}$ prefactor, giving the ergodic capacity of the no-fog channel $h=\nu h_m h_f$,
\begin{align}
C_{\mathrm{erg}}&=\sum_{i=1}^{K}\frac{\rho^2\alpha_i}{2\ln2\,\Upsilon^{\frac{\beta_i}{2}}\nu^{\beta_i}S_0^{\beta_i}}
 I_{3,3}^{3,1}\!\left[\frac{\zeta_i}{\sqrt{\Upsilon}\,\nu S_0}\,\middle|\,
\right.\notag\\&\hspace{1mm}\left.\begin{array}{c}
(-\frac{\beta_i}{2},\frac12,1),(1+\rho^2-\beta_i,1,1),(1-\frac{\beta_i}{2},\frac12,1)
\\
(-\frac{\beta_i}{2},\frac12,2),(0,1,1),(\rho^2-\beta_i,1,1)\end{array}
\right].
\label{eq:g.3}
\end{align}
Unlike the BER and outage cases, this limit is not a Fox~$H$-function. The lower triple $(-\tfrac{\beta_i}{2},\tfrac12,2)$ carries exponent two. This gives a squared factor $\Gamma^{2}(\cdot)$ whose coincident poles violate the distinct-pole requirement. The result is a genuine $I$-function. The reason is that the capacity integrates $\ln(1+\gamma)$ against $f_\gamma$ through the Meijer~$G$-function. In contrast, \cite[Eq.~(15)]{10663782} integrates $\ln(1+\Upsilon|h|^2)$ against $f_{|h|}$ and obtains a Fox~$H$ form. Both forms represent the same no-fog ergodic capacity. We evaluated them in MATLAB over a wide SNR range, and they match to machine precision. Thus \cite{10663782} is recovered as the $\varphi\to0$ limit in all three metrics. 

\bibliographystyle{IEEEtran}
\bibliography{IEEEabrv,reference}

\begin{IEEEbiography}
[{\includegraphics[width=1in,height=1.5 in,clip,keepaspectratio]{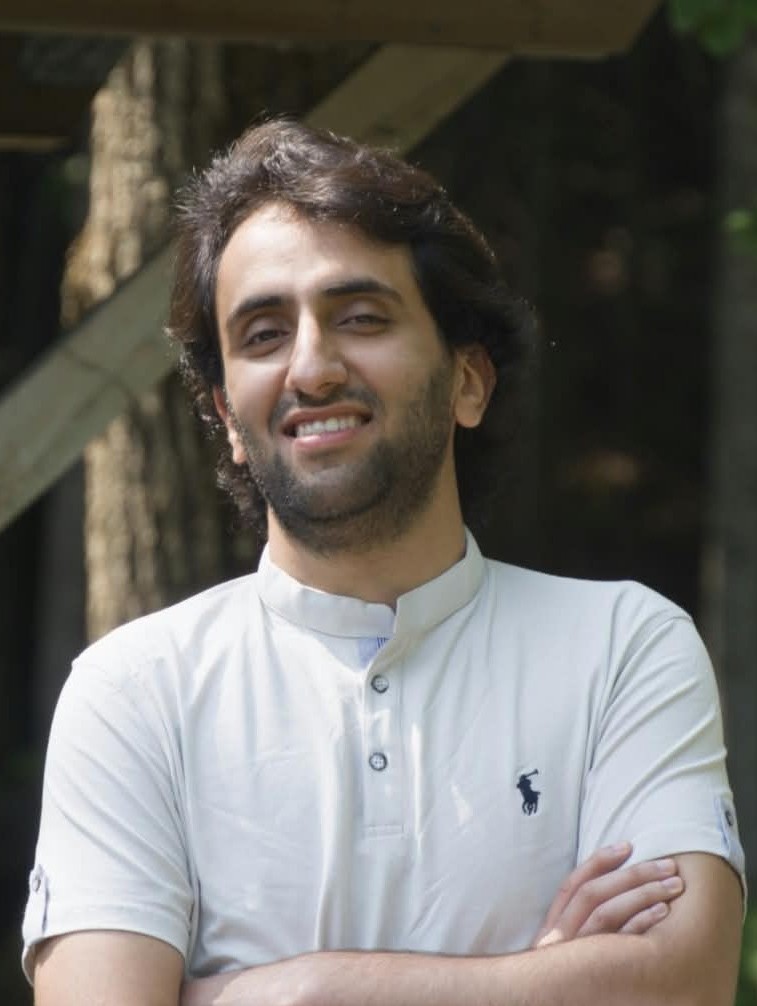}}] {Almutasem Bellah Enad}(Graduate Student Member, IEEE) is currently pursuing the Ph.D. degree in Electrical and Computer Engineering at the University of Alberta, Canada. He received the M.Eng. degree in Electrical and Computer Engineering from the American University of Beirut (AUB), Lebanon, in 2025. He received the B.Eng. degree in Electronics and Communications Engineering from Damascus University, Syria, in 2023, graduating as the top-ranked student in his class and receiving the Award for Academic Excellence. In the summer of 2025, he was a Student Visiting Researcher at the Information Science Laboratory at King Abdullah University of Science and Technology (KAUST), Saudi Arabia. His research interests include signal processing for wireless communications, terahertz communications, and next-generation wireless networks. He has served as a Teaching Assistant with the Department of Electrical and Computer Engineering at AUB and as a reviewer for various IEEE journals and conferences.
\end{IEEEbiography}

\begin{IEEEbiography}
[{\includegraphics[width=1in,height=1.25in,clip,keepaspectratio]{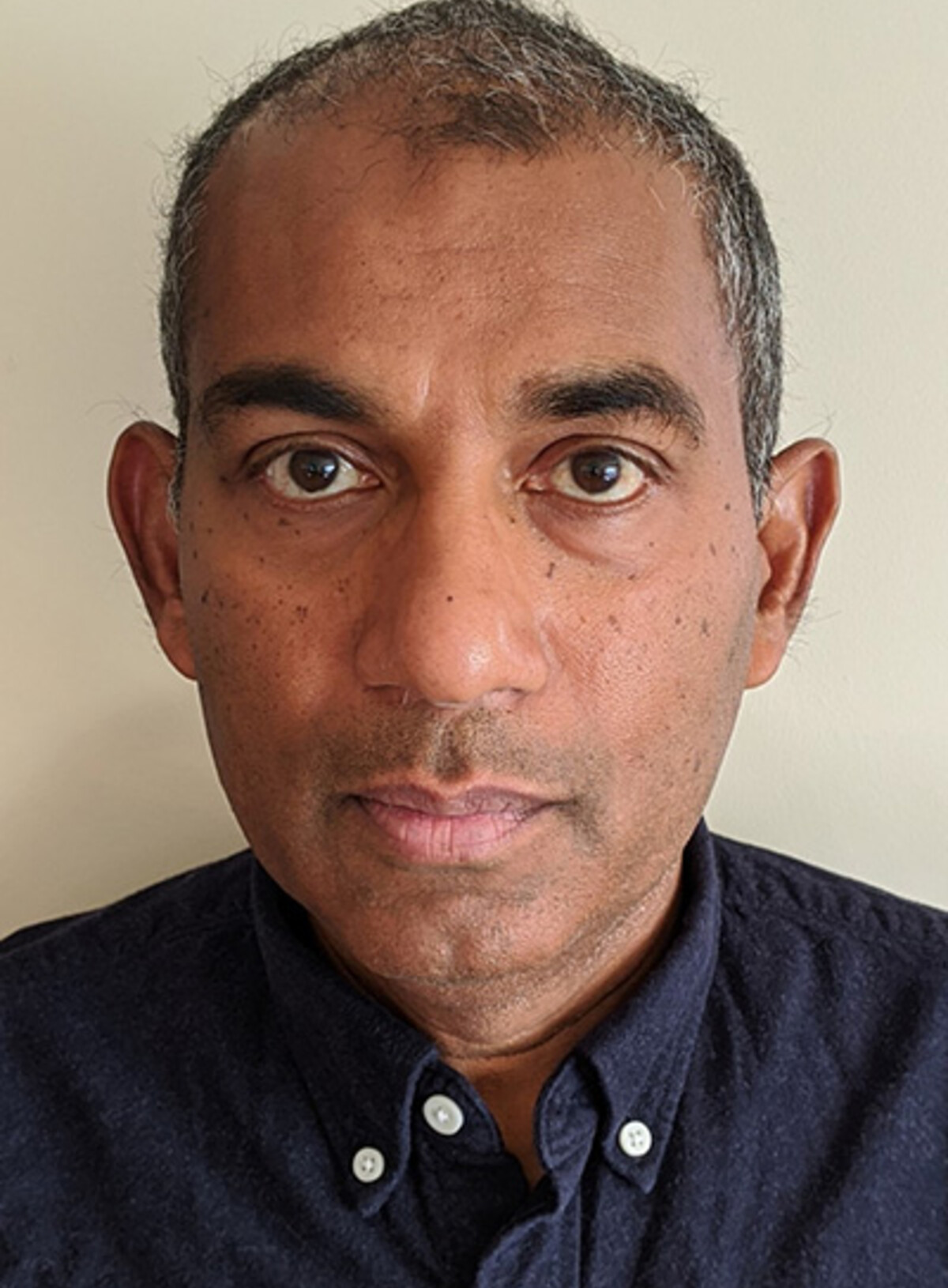}}]
{Chintha Tellambura} (Fellow, IEEE) received the B.Sc. degree with first-class honors in electrical and electronic engineering from the University of Moratuwa, Sri Lanka, the M.Sc. degree in electrical engineering from King's College London, U.K., and the Ph.D. degree in electrical engineering from the University of Victoria, Canada. From 1997 to 2002, he was at Monash University in Australia. He is currently a Professor in the Department of Electrical and Computer Engineering at the University of Alberta, Canada.
He has authored or coauthored more than 650 journal and conference papers (H-index =90, Google Scholar). His current research interests include sixth-generation (6G) wireless networks, machine learning for wireless communications, and signal processing.

Dr. Tellambura was elevated to IEEE Fellow in 2011 for contributions to physical-layer wireless communication theory and elected a Fellow of the Canadian Academy of Engineering in 2017. His honors include Best Paper Awards at the 2012 IEEE Communication Theory Symposium and the 2017 IEEE
International Conference on Communications (ICC), as well as the McCalla Professorship and the Killam Annual Professorship from the University of Alberta. He has been included in the Stanford--Elsevier World's Top 2\% Scientists list in both the career-long and single-year impact categories for seven consecutive editions (2019--2025). In the 2026 edition, he was ranked among the top 0.06\% of researchers in Networking and Telecommunications for career-long impact.
Dr. Tellambura served as an Editor of the \textit{IEEE Transactions on Communications} from 1999 to 2011 and the \textit{IEEE Transactions on Wireless Communications} from 2001 to 2007, and as Area Editor for Wireless Communications Systems and Theory from 2007 to 2012.

\end{IEEEbiography}
\end{document}